\documentclass[12pt]{article}
\pdfoutput=1
\usepackage{amsmath}
\usepackage{amssymb}
\usepackage{physics}
\usepackage{tensor}
\usepackage{float}
\usepackage{tabularx}
\usepackage{array}
\usepackage{mathrsfs}
\usepackage{booktabs}
\usepackage{multirow}
\usepackage{graphicx}
\usepackage{caption}
\usepackage{xparse}
\usepackage{ifthen}
\usepackage[dvipsnames]{xcolor}
\usepackage[numbers,sort&compress]{natbib}
\usepackage[hidelinks]{hyperref}
\usepackage{tikz}
\usetikzlibrary{decorations.pathmorphing,decorations.pathreplacing}
\usepackage{microtype}
\AtBeginDocument{\abovedisplayshortskip=\abovedisplayskip\belowdisplayshortskip=\belowdisplayskip}
\newcommand{\comma}{\mathclose{}\, ,}
\renewcommand{\stop}{\mathclose{}\, .}

\renewcommand{\vec}[1]{\boldsymbol{#1}}
\newcommand{\set}[1]{\left\{\,#1\,\right\}}

\renewcommand{\dim}{D}
\newcommand{\ep}{\varepsilon}
\newcommand{\leviCivita}{\varepsilon}

\newcommand{\bjorken}{x}
\newcommand{\bjorkenInv}{\omega}
\newcommand{\XOne}{\xi}
\newcommand{\mSquared}{m^2}
\newcommand{\scale}{\mu}
\newcommand{\muSquared}{\scale^2}
\newcommand{\qSquared}{q^2}
\newcommand{\QSquared}{Q^2}

\renewcommand{\vector}{\mathrm{v}}
\newcommand{\axial}{\mathrm{a}}
\newcommand{\light}{\mathrm{l}}
\newcommand{\heavy}{\mathrm{h}}
\newcommand{\hadron}{\mathrm{P}}
\newcommand{\boson}[1]{\mathrm{b}_{#1}}
\newcommand{\gammaFive}{\gamma_5}
\newcommand{\alphaStrongRen}{\alpha_s}
\newcommand{\aStrongRen}{a_s}

\newcommand{\operator}{O}

\newcommand{\symmetric}{\mathrm{S}}

\newcommand{\partonQuark}{\mathrm{q}}
\newcommand{\partonGluon}{\mathrm{g}}
\newcommand{\partonCharm}{\mathrm{c}}
\newcommand{\flavour}{\mathrm{f}}
\newcommand{\parton}{\mathrm{p}}
\newcommand{\pureSinglet}{\mathrm{ps}}
\newcommand{\nonSinglet}{\mathrm{ns}}

\newcommand{\NC}{\mathrm{NC}}
\newcommand{\CC}{\mathrm{CC}}

\newcommand{\propagator}{D}

\newcommand{\FDelta}[1]{\delta\!\left( #1 \right)}
\newcommand{\FGamma}[1]{\Gamma\!\left( #1 \right)}
\NewDocumentCommand{\dotProduct}{O{}mm}{
\ifthenelse{\equal{#2}{#3}}
{\def\dotProductTerm{#2^2}}
{\def\dotProductTerm{#2 \cdot #3}}
\ifthenelse{\equal{#1}{}}
{\ensuremath{\dotProductTerm}}
{\ensuremath{\left( \dotProductTerm \right)^{#1}}}
}

\NewDocumentCommand{\ome}{O{N} m m}{
A_{#2,#3}(#1)
}
\NewDocumentCommand{\coef}{O{N} m O{}}{%
C_{#2\IfNoValueTF{#3}{}{,#3}}(#1)%
}
\NewDocumentCommand{\coefmom}{O{N} m m m}{c^{(#3,#4)}_{#2}(#1)}
\newcommand{\harmonicProjector}{\mathcal{P}_N}
\newcommand{\betaFunction}[1]{\beta_{#1}}
\NewDocumentCommand{\adim}{O{N} m m m}{%
\gamma^{(#4)}_{#2#3}(N)%
}

\newcommand{\mzv}[1]{\zeta_{#1}}
\newcommand{\chen}{\mathrm{F}}
\newcommand{\chenHat}{\hat{\chen}}

\NewDocumentCommand{\vectorChain}{o m m m m}{%
\IfNoValueTF{#1}
{\tensor{#2}{#3{\lambda_{#4}}} \dots \tensor{#2}{#3{\lambda_{#5}}}}%
{\tensor{#2}{#3{\{ \lambda_{#4}}} \dots \tensor{#2}{#3{\lambda_{#5}\} }} }%
}

\newcommand{\period}{\varpi}
\newcommand{\periodSymSquare}{\phi}
\newcommand{\dPeriodSymSquare}{\dot{\periodSymSquare}}

\newcommand{\transcendental}{G}
\NewDocumentCommand{\NCtranscendental}{o}{\transcendental^{\NC\IfValueT{#1}{,(#1)}}}
\newcommand{\wronskian}{W}
\NewDocumentCommand{\NCwronskian}{o}{\wronskian^{\NC\IfValueT{#1}{,(#1)}}}
\NewDocumentCommand{\CCwronskian}{o}{\wronskian^{\CC\IfValueT{#1}{,(#1)}}}
\newcommand{\connection}{B}
\newcommand{\systemMatrix}{A}
\newcommand{\squareRoot}{r}
\newcommand{\sunriseVariable}{\tilde{\bjorkenInv}}
\newcommand{\connectionEntry}{a}
\NewDocumentCommand{\NCconnectionEntry}{o m}{\connectionEntry_{\mathrm{#2}}^{\NC\IfValueT{#1}{,(#1)}}}
\NewDocumentCommand{\CCconnectionEntry}{o m}{\connectionEntry_{\mathrm{#2}}^{\CC\IfValueT{#1}{,(#1)}}}
\NewDocumentCommand{\NCconnection}{o}{\connection^{\NC\IfValueT{#1}{,(#1)}}}
\NewDocumentCommand{\CCconnection}{o}{\connection^{\CC\IfValueT{#1}{,(#1)}}}

\newcommand{\rotation}{T}
\NewDocumentCommand{\NCrotation}{o}{\rotation^{\NC\IfValueT{#1}{,(#1)}}}
\NewDocumentCommand{\CCrotation}{o}{\rotation^{\CC\IfValueT{#1}{,(#1)}}}

\newcommand{\picardFuchs}{\mathcal{L}}

\newcommand{\basis}{\mathcal{B}}
\newcommand{\master}{I}
\newcommand{\masterCanonical}{J}
\newcommand{\basisChange}{T}

\NewDocumentCommand{\colCA}{e{^}}{\colHighlight{C_A\IfValueT{#1}{^{#1}}}}
\NewDocumentCommand{\colCF}{e{^}}{\colHighlight{C_F\IfValueT{#1}{^{#1}}}}
\NewDocumentCommand{\colTF}{e{^}}{\colHighlight{T_F\IfValueT{#1}{^{#1}}}}
\NewDocumentCommand{\colNA}{e{^}}{\colHighlight{N_A\IfValueT{#1}{^{#1}}}}
\NewDocumentCommand{\colNF}{e{^}}{\colHighlight{N_F\IfValueT{#1}{^{#1}}}}

\newcommand{\lightSet}[1]{\light_{\set{#1}}}
\newcommand{\lightBarSet}[1]{\overline{\light}_{\set{#1}}}
\newcommand{\heavySet}[1]{\heavy_{\set{#1}}}
\NewDocumentCommand{\flvNL}{e{^}}{\flvHighlight{n_\light\IfValueT{#1}{^{#1}}}}
\NewDocumentCommand{\flvNH}{e{^}}{\flvHighlight{n_\heavy\IfValueT{#1}{^{#1}}}}
\NewDocumentCommand{\flvNF}{e{^}}{\flvHighlight{n_\flavour\IfValueT{#1}{^{#1}}}}
\NewDocumentCommand{\flvBracket}{m m O{}}{\flvHighlight{\langle #1 \rangle^{#2} #3}}

\NewDocumentCommand{\flvLbarVVQ}{o}{\flvBracket{\lightBarSet{\vector,\vector}}{\partonQuark}[\IfValueT{#1}{#1}]}
\NewDocumentCommand{\flvLVVQ}{o}{\flvBracket{\lightSet{\vector,\vector}}{\partonQuark}[\IfValueT{#1}{#1}]}
\NewDocumentCommand{\flvHVVQ}{o}{\flvBracket{\heavySet{\vector,\vector}}{\partonQuark}[\IfValueT{#1}{#1}]}
\NewDocumentCommand{\flvLVVG}{o}{\flvBracket{\lightSet{\vector,\vector}}{\partonGluon}[\IfValueT{#1}{#1}]}
\NewDocumentCommand{\flvHVVG}{o}{\flvBracket{\heavySet{\vector,\vector}}{\partonGluon}[\IfValueT{#1}{#1}]}
\NewDocumentCommand{\flvLbarAAQ}{o}{\flvBracket{\lightBarSet{\axial,\axial}}{\partonQuark}[\IfValueT{#1}{#1}]}
\NewDocumentCommand{\flvLAAG}{o}{\flvBracket{\lightSet{\axial,\axial}}{\partonGluon}[\IfValueT{#1}{#1}]}
\NewDocumentCommand{\flvHAAG}{o}{\flvBracket{\heavySet{\axial,\axial}}{\partonGluon}[\IfValueT{#1}{#1}]}
\NewDocumentCommand{\flvLbarVAQ}{o}{\flvBracket{\lightBarSet{\vector,\axial}}{\partonQuark}[\IfValueT{#1}{#1}]}

\newcommand{\colHighlight}[1]{#1}
\newcommand{\flvHighlight}[1]{#1}

\newcommand{\strutTwo}{\vphantom{\Big(}}
\newcommand{\strutThree}{\vphantom{\bigg(}}
\newcommand{\strutFour}{\vphantom{\Bigg(}}

\NewDocumentCommand{\graph}{O{0.25\textwidth} m}{\vcenter{\hbox{\includegraphics[width=#1]{#2}}}}

\newcolumntype{C}{>{\centering\arraybackslash}p{\dimexpr(\linewidth-5\tabcolsep*2)/4\relax}}

\newcommand{\namedLogarithm}[1]{\mathrm{L}_{#1}}
\newcommand{\logXi}{\namedLogarithm{\XOne}}

\newcommand{\kernelForm}{\Omega}
\newcommand{\kernelZ}{Z}
\newcommand{\kernelX}{X}
\newcommand{\kernelY}{Y}

\NewDocumentCommand{\omeMassive}{O{} m}{A^{#1}_{#2}}
\NewDocumentCommand{\coefMassless}{O{} m}{\tilde{C}^{#1}_{#2}}

\allowdisplaybreaks[4]
\makeatletter
\makeatother

\begin{document}

\title{\vskip-3cm{\baselineskip14pt
\begin{flushleft}
\normalsize
\end{flushleft}} \vskip2.5cm
Heavy-Quark Charged-Current Deep-Inelastic Scattering at NNLO in QCD
\\[3ex]}

\bigskip
\author{
Marco Klann$^{a}$,
Sven-Olaf Moch$^{a}$,
Pooja Mukherjee$^{a}$,
Narayan Rana$^{b,c}$
\\[3ex]
\\
{\small\it (a) II. Institute for Theoretical Physics,  University of Hamburg} \\
{\small\it Luruper Chaussee 149,
D-22761 Hamburg, Germany}
\\[1ex]
{\small\it (b) School of Physical Sciences, National Institute of Science Education and Research} \\
{\small\it 752050 Jatni, India}
\\[1ex]
{\small\it (c) Homi Bhabha National Institute, Training School Complex,
Anushakti Nagar}\\
{\small\it 400094 Mumbai, India}
}

\date{}

\maketitle

\begin{abstract}
\noindent

We present an analytical calculation of the next-to-next-to-leading-order (NNLO) QCD corrections to heavy-quark production in charged-current deep-inelastic scattering, retaining the full dependence on the heavy-quark mass $m$. We obtain the coefficient functions for all unpolarised structure functions in all partonic channels, including contributions from final states with three heavy quarks.
In particular, the structure functions of $F_4$ and $F_5$ are given for the first time at this order.
All results are iterated integrals over logarithmic and elliptic kernels, where the latter arise from a single sector in the three-heavy-quark final state.
The results reproduce the factorisation at large virtualities $Q$ of the exchanged gauge boson, $Q^2 \gg m^2$, the soft-gluon terms at threshold, the sum rules and the exact second Mellin moments obtained from the operator product expansion.
They are compared with recent analytic results for $F_2$, $F_L$ and $F_3$, and agreement is found.
\end{abstract}

\thispagestyle{empty}

\newpage

\section{Introduction}
\label{sec:introduction}

Charged-current deep-inelastic scattering (CC DIS) of neutrinos off nucleons probes quark flavour through $W$-boson exchange. In particular, charm production proceeds predominantly through the Cabibbo-favoured transition from a strange to a charm quark, providing direct sensitivity to the strange-quark parton distribution function (PDF) of the nucleon~\cite{Alekhin:2014sya,Alekhin:2017olj}.
Existing neutrino dimuon measurements from NuTeV~\cite{NuTeV:2007uwm}, CHORUS~\cite{CHORUS:2008vjb} and NOMAD~\cite{NOMAD:2013hbk} provide important constraints on this distribution.
They probe moderate virtualities $Q^2$, with many data points close to the charm-production threshold, where terms suppressed by powers of $m^2/Q^2$, with $m$ denoting the charm-quark mass, can be sizeable.
Consequently, an expansion in $m$ is insufficient, and precise theoretical predictions retaining the full mass dependence are essential for extracting the strange-quark distribution from neutrino scattering data.
This need will become even more pressing with future high-statistics neutrino programmes, notably the proposed SHiP experiment at CERN~\cite{Alekhin:2015byh} and the LHC forward neutrino programme. The latter has already observed collider neutrinos with FASER~\cite{FASER:2023zcr} and could be further developed through the proposed Forward Physics Facility (FPF)~\cite{Feng:2022inv}.

In perturbative quantum chromodynamics (QCD), the next-to-leading-order (NLO), $\order{\aStrongRen}$, corrections have long been known~\cite{Gottschalk:1980rv,Gluck:1996ve,Blumlein:2011zu}.
Modern global PDF  fits~\cite{Alekhin:2024bhs,Bailey:2020ooq,Hou:2019efy,
NNPDF:2021njg}, however, require the next-to-next-to-leading-order (NNLO), $\order{\aStrongRen^2}$, corrections. These were first obtained numerically at the cross-section level in~\cite{Berger:2016inr,Gao:2017kkx}.
Analytic results were long restricted to virtualities much larger than the squared heavy-quark mass, where the coefficient functions factorise into massive operator matrix elements (OMEs) and massless coefficient functions~\cite{Buza:1995ie,Buza:1997mg,Blumlein:2014fqa}.
This approach has since been extended to three loops~\cite{Behring:2015roa,Ablinger:2025joi}.
Only recently have analytic NNLO results with the full mass dependence been presented, for $F_2$, $F_L$ and $F_3$~\cite{Caola:2026kvl}, as well as for heavy quarks in the initial state~\cite{Kudashkin:2026uaf}.

In this work, we provide analytic NNLO corrections to heavy-quark production in CC DIS, retaining the full dependence on the heavy-quark mass. We obtain the coefficient functions for all unpolarised structure functions, $F_1$ to $F_5$ and $F_L$, in all partonic channels, including contributions from final states with three heavy quarks. The coefficient functions for $F_4$ and $F_5$ are new at this order. These latter structure functions contribute to neutrino DIS in proportion to the squared lepton mass~\cite{Albright:1974ts} and thus become relevant for scattering involving $\tau$ neutrinos~\cite{Kretzer:2002fr,Jeong:2010nt}.

All master integrals are expressed in terms of iterated integrals over logarithmic kernels, with the exception of a single elliptic sector arising in the final state with three heavy quarks.
A companion paper applies the same method to neutral-current (NC) DIS~\cite{Klann:2026nc}, and we therefore describe the method here in detail.
We have performed several independent checks of our results. They reproduce the factorised form at large virtualities, $Q^2 \gg m^2$, the predictions of threshold resummation~\cite{Corcella:2003ib}, the sum rules and the second Mellin moments obtained from the operator product expansion. In addition, we compare our results with existing analytic calculations at NLO~\cite{Gottschalk:1980rv,Gluck:1996ve,Blumlein:2011zu,Kretzer:2002fr} and at NNLO~\cite{Blumlein:2014fqa,Caola:2026kvl}.

The remainder of this paper is organised as follows. In Sec.~\ref{sec:structureFunctions}, we introduce the structure functions and the coefficient functions, whose computation is described in Sec.~\ref{sec:method}. An independent computation of the Mellin moments using the operator product expansion follows in Sec.~\ref{sec:mellinMoments}. In Sec.~\ref{sec:results}, we then discuss the structure of the results, their behaviour at large virtualities and their comparison with the literature, before summarising our findings and giving an outlook in Sec.~\ref{sec:outlook}. The appendices collect the integration kernels and the exact second moments, and relate the elliptic functions appearing in the coefficient functions to those arising in the Mellin moments.

\section{Structure Functions and Kinematics}
\label{sec:structureFunctions}
\subsection{Hadronic Tensor}
\label{subsec:hadronicTensor}
To set the stage, we consider CC DIS of a neutrino or an antineutrino off an unpolarised hadron with future-directed time-like momentum $p$,
\begin{align}
\label{eq:process}
\strutTwo \nu_\ell(k) + \hadron(p) &\to \ell^-(k') + X \comma\\
\strutTwo \bar{\nu}_\ell(k) + \hadron(p) &\to \ell^+(k') + X \comma
\end{align}
mediated by a $W$ boson with space-like momentum $q = k - k'$ and virtuality $\QSquared = -\qSquared$.
As usual, the Bjorken variable is $\bjorken = \QSquared/(2\, \dotProduct{p}{q})$.
The quarks couple to the $W$ boson through the charged current
\begin{equation}
\label{eq:chargedCurrent}
J^\mu = \sum_{i,j} V_{ij}\, \bar{\psi}_{u_i}\, \gamma^\mu \big( 1 - \gammaFive \big)\, \psi_{d_j} \comma
\end{equation}
where $V_{ij}$ are the elements of the Cabibbo-Kobayashi-Maskawa (CKM) matrix.

Throughout, we consider QCD with $\flvNL$ massless quark flavours, denoted by $\partonQuark$, and $\flvNH$ heavy quark flavours of mass $m$, collectively denoted by $\mathrm{Q}$.
We set $\flvNH=1$ for the calculation presented here, so that the charged current
connects only massless and heavy quarks.
With two or more heavy flavours, additional transitions between heavy quarks would also be possible. We nevertheless keep $\flvNH$ explicit to track contributions from closed heavy-quark loops. Accordingly, we distinguish two types of transitions: those between massless quarks, described by the massless coefficient functions~\cite{Zijlstra:1992qd,Moch:1999eb}, and those converting a massless quark into a heavy quark, which are the subject of this work.

For the current defined in Eq.~\eqref{eq:chargedCurrent}, the hadronic tensor is given by the Fourier transform of the product of the current with its adjoint, evaluated between the hadronic states.
\begin{equation}
\label{eq:hadronicTensor}
W_{\mu\nu}(p,q) = \frac{1}{4\pi} \int \dd[4]{z}\, e^{i \dotProduct{q}{z}} \bra{\hadron} J^\dagger_\mu(z)\, J_\nu(0) \ket{\hadron} \stop
\end{equation}
By Lorentz covariance, it is a linear combination of the tensors $g_{\mu\nu}$, $p_\mu p_\nu$, $q_\mu q_\nu$ and $\leviCivita_{\mu\nu\alpha\beta}\, q^\alpha p^\beta$, and of the symmetric and antisymmetric products
\begin{align}
\label{eq:symmetrisation}
\strutThree p_{(\mu} q_{\nu)} &= \frac{1}{2} \big( p_\mu q_\nu + p_\nu q_\mu \big) \comma\\
\strutThree p_{[\mu} q_{\nu]} &= \frac{1}{2} \big( p_\mu q_\nu - p_\nu q_\mu \big) \stop
\end{align}
The antisymmetric product $p_{[\mu} q_{\nu]}$ is excluded if CP violation in the strong interaction is neglected, leaving five structure functions,
\begin{equation}
\label{eq:fiveStructureFunctions}
W_{\mu\nu} = -g_{\mu\nu}\, F_1 + \frac{p_\mu p_\nu}{\dotProduct{p}{q}}\, F_2 - i\, \leviCivita_{\mu\nu\alpha\beta}\, \frac{q^\alpha p^\beta}{2\, \dotProduct{p}{q}}\, F_3 + \frac{q_\mu q_\nu}{\dotProduct{p}{q}}\, F_4 + \frac{p_{(\mu} q_{\nu)}}{\dotProduct{p}{q}}\, F_5 \stop
\end{equation}
Of these tensor structures, only the one multiplying $F_3$ is transverse to $q$.
Transversality of the hadronic tensor itself is guaranteed only for a conserved current.
To separate the transverse part from the rest, we therefore introduce the tensors
\begin{align}
\label{eq:transverseTensors}
\strutThree e_{\mu\nu} &= g_{\mu\nu} - \frac{q_\mu q_\nu}{\qSquared} \comma\\
\label{eq:transverseTensorsD}
\strutThree d_{\mu\nu} &= -g_{\mu\nu} - \frac{4\bjorken}{\qSquared}\, p_{(\mu} q_{\nu)} - \frac{4\bjorken^2}{\qSquared}\, p_\mu p_\nu \comma
\end{align}
in terms of which the hadronic tensor reads
\begin{equation}
\label{eq:transverseDecomposition}
W_{\mu\nu} = \frac{1}{2\bjorken} \Big[ e_{\mu\nu}\, F_L + d_{\mu\nu}\, F_2 \Big] - i\, \leviCivita_{\mu\nu\alpha\beta}\, \frac{q^\alpha p^\beta}{2\, \dotProduct{p}{q}}\, F_3 + \frac{q_\mu q_\nu}{\dotProduct{p}{q}}\, F_4' + \frac{p_{(\mu} q_{\nu)}}{\dotProduct{p}{q}}\, F_5' \stop
\end{equation}
Here, $F_L = F_2 - 2\bjorken F_1$ is the longitudinal structure function, whilst the non-transverse structure functions are defined as
\begin{align}
\label{eq:nonTransverse}
\strutThree F_4' &= F_4 + \frac{F_1}{2\bjorken} - \frac{F_2}{4\bjorken^2} \comma\\
\label{eq:nonTransverseFive}
\strutThree F_5' &= F_5 - \frac{F_2}{\bjorken} \stop
\end{align}
Consequently, the hadronic tensor is transverse if and only if $F_4'$ and $F_5'$ vanish, in which case $F_4$ and $F_5$ follow from $F_L$ and $F_2$.

The vector and axial-vector parts of the current decompose the hadronic tensor into a vector-vector (VV) part, an axial-axial (AA) part and two mixed parts (AV and VA).
Being odd under parity, the mixed parts yield $F_3$, whereas the VV and AA parts yield the other four structure functions.
Whether the latter are transverse depends on the masses of the quarks involved.
For quark fields $\psi_1$ and $\psi_2$ of masses $m_1$ and $m_2$, the divergences of the two currents are given by
\begin{align}
\label{eq:divergences}
\strutTwo \partial_\mu \big( \bar{\psi}_1\, \gamma^\mu\, \psi_2 \big) &= i \big( m_1 - m_2 \big)\, \bar{\psi}_1\, \psi_2 \comma\\
\label{eq:divergencesAxial}
\strutTwo \partial_\mu \big( \bar{\psi}_1\, \gamma^\mu \gammaFive\, \psi_2 \big) &= i \big( m_1 + m_2 \big)\, \bar{\psi}_1\, \gammaFive\, \psi_2 \comma
\end{align}
so that the vector current is conserved only between quarks of equal mass, and the axial-vector current only between massless quarks.
For transitions between a light quark and a heavy quark, neither the vector nor the axial-vector current is conserved. Consequently, both $F_4'$ and $F_5'$ are non-zero, and all five structure functions must be computed.
For transitions between massless quarks, in contrast, these two combinations vanish, while $F_4$ and $F_5$ need not vanish individually.
In the cross section, $F_4'$ and $F_5'$ contribute only through terms proportional to the squared lepton mass, since the leptonic tensor is transverse for a massless lepton.

A further simplification concerns the axial anomaly~\cite{Adler:1969gk,Bell:1969ts}.
Because QCD conserves flavour, both currents attach to the same quark line, and no anomalous triangle subgraphs arise.
Along this line, the two currents separate a massless segment from a massive segment,
\begin{equation}
\label{eq:chargedCurrentLine}
\gammaFive\, \gamma^\mu \Big( \text{massless segment} \Big)\, \gammaFive\, \gamma^\nu \Big( \text{massive segment} \Big) \comma
\end{equation}
where the massless segment, together with $\gamma^\mu$, contains an even number of Dirac matrices.
An anticommuting $\gammaFive$ passes through it without a change of sign and meets the second one, so that the AA and VV parts coincide.
Between two massive quarks, of equal or different mass, both segments contain mass terms, and the argument fails.

All calculations are carried out in $\dim = 4 - 2\ep$ space-time dimensions~\cite{tHooft:1972tcz,Bollini:1972ui}, with $\gammaFive$ treated in the Larin scheme~\cite{Larin:1993tq},
\begin{equation}
\label{eq:larin}
\gamma^\mu \gammaFive = \frac{i}{6}\, \leviCivita^{\mu\nu\rho\sigma}\, \gamma_\nu \gamma_\rho \gamma_\sigma \comma
\end{equation}
with the conventions
\begin{align}
\label{eq:gammaFiveConvention}
\strutTwo \gammaFive &= i \gamma^0 \gamma^1 \gamma^2 \gamma^3 \comma\\
\strutTwo \leviCivita_{0123} &= -\leviCivita^{0123} = 1 \comma
\end{align}
whilst products of two Levi-Civita tensors are evaluated as determinants of metric tensors,
\begin{equation}
\label{eq:levicivitaProduct}
\leviCivita^{\mu_1\mu_2\mu_3\mu_4}\, \leviCivita_{\nu_1\nu_2\nu_3\nu_4} = -\det\big( g^{\mu_i}{}_{\nu_j} \big)_{i,j = 1}^{4} \stop
\end{equation}
Together with the renormalisation constants $Z_A$ and $Z_5$~\cite{Larin:1991tj}, this scheme is equivalent to an anticommuting $\gammaFive$.
The explicit comparison of the AA and VV results in Sec.~\ref{subsec:methodRenormalisation} confirms this equivalence.
\subsection{Coefficient Functions}
\label{subsec:coefficientFunctions}
Collinear factorisation separates the long-distance physics from the short-distance physics.
Each structure function is a convolution of universal, non-perturbative parton distributions $f_k$ with process-dependent coefficient functions $C_{i,k}$ that are calculable in perturbation theory,\footnote{Following standard conventions, the left-hand side of Eq.~\eqref{eq:collinearFactorisation} is to be understood as $F_2/\bjorken$, $F_L/\bjorken$ and $\bjorken F_4$ for $i = 2$, $L$ and $4$, respectively.}
\begin{equation}
\label{eq:collinearFactorisation}
F_i(\bjorken, \QSquared) = \sum_{k} \int_{\bjorken}^{1} \frac{\dd{z}}{z}\, f_k\!\left( \frac{\bjorken}{z}, \mu_F^2 \right) C_{i,k}\!\left( z, \XOne, \frac{\mu_F^2}{\QSquared} \right) \comma
\end{equation}
where $\mu_F$ is the factorisation scale and the sum runs over the gluon and the $\flvNL$ light quarks and antiquarks.
The CKM matrix elements multiply each transition and are omitted hereafter.
For a parton with light-like momentum $\hat{p}$, the coefficient functions depend on the partonic scaling variable and on the mass ratio,
\begin{equation}
\label{eq:variablesXi}
z = \frac{\QSquared}{2\, \dotProduct{\hat{p}}{q}} \comma \qquad \XOne = \frac{\mSquared}{\QSquared} \comma
\end{equation}
and are expanded in the strong coupling $\aStrongRen = \alphaStrongRen/(4\pi)$,
\begin{equation}
\label{eq:coefficientExpansion}
C_{i,k} = \sum_{n \geq 0} \aStrongRen^n\, C^{(n)}_{i,k} \stop
\end{equation}

Only the quark channel contributes at the Born level, $\order{\aStrongRen^0}$.
The gluon channel opens at NLO, $\order{\aStrongRen}$, and the pure-singlet quark channel at $\order{\aStrongRen^2}$, the NNLO considered here.
Since the current produces a single heavy quark and gluon splitting adds pairs, every final state contains one or three heavy quarks.
Kinematically, a final state with $n_\mathrm{Q}$ heavy quarks requires $(\hat{p} + q)^2 \geq n_\mathrm{Q}^2\, \mSquared$, that is,
\begin{equation}
\label{eq:partonicThresholdZ}
z \leq \frac{1}{1 + n_\mathrm{Q}^2\, \XOne} \comma \qquad n_\mathrm{Q} \in \set{1, 3} \comma
\end{equation}
where three heavy quarks first appear at NNLO.

\section{Method}
\label{sec:method}
\subsection{Amplitude Computation}
\label{subsec:amplitudeGeneration}

We compute the coefficient functions from the forward-scattering amplitudes of the partonic processes
\begin{equation}
\label{eq:forwardReaction}
\boson{1}(q) + \parton(\hat{p}) \to \boson{2}(q) + \parton(\hat{p}) \comma \qquad \boson{1}, \boson{2} \in \set{\mathrm{A}, \mathrm{V}} \comma
\end{equation}
where $\mathrm{A}$ and $\mathrm{V}$ denote the axial-vector and vector currents, and $\parton$ is a light quark $\partonQuark$ or a gluon $\partonGluon$.
In these kinematics, the dependence on $\hat{p}$ is carried by a single variable,
\begin{equation}
\label{eq:variables}
\bjorkenInv = \frac{1}{z} \stop
\end{equation}
Two complementary pieces of information can be extracted from this amplitude. Its expansion around vanishing $\hat{p}$ yields the Mellin moments discussed in Sec.~\ref{sec:mellinMoments}, while its discontinuity across the physical cut gives the contributions of the corresponding partonic processes.
\begin{align}
\label{eq:quarkReactions}
\strutTwo \boson{} + \partonQuark &\to X \comma \qquad X \in \set{ \mathrm{Q},\; \mathrm{Q}\partonGluon,\; \mathrm{Q}\partonGluon\partonGluon,\; \mathrm{Q}\partonQuark\bar{\partonQuark},\; \mathrm{Q}\mathrm{Q}\bar{\mathrm{Q}} } \comma\\
\label{eq:gluonReactions}
\strutTwo \boson{} + \partonGluon &\to X \comma \qquad X \in \set{ \mathrm{Q}\bar{\partonQuark},\; \mathrm{Q}\bar{\partonQuark}\partonGluon } \comma
\end{align}
with their virtual corrections through $\order{\aStrongRen^2}$, where $\boson{}$ stands for either current.
We use two setups, which differ in the generation of the graphs and in the extraction of the structure functions.

In the first setup, all graphs contributing to Eq.~\eqref{eq:forwardReaction} up to two loops are generated with \textsc{Form}~\cite{Kaneko:1994fd,Davies:2026cci}, with the two currents as external fields (Tab.~\ref{tab:graphs}).
Closed quark loops without current insertions are either light or heavy.
The coefficient functions fall into two classes, according to the position of the currents.
Both currents lie on the open quark line in the non-singlet (ns) case and on a closed loop in the pure-singlet (ps) case.
On such a loop, one segment is massless and the other massive, and the final state contains either the heavy quark or the heavy antiquark.
As the two cases differ only in the sign of $F_3$, the gluon and pure-singlet functions given below refer to the production of the heavy quark.
In the non-singlet channel, an incoming antiquark contributes from $\order{\aStrongRen^2}$ through interference graphs, which define the functions $C_{i,\bar{\partonQuark}}$.
Gluon propagators are taken in Feynman gauge.
Since the polarisations of an external gluon are summed covariantly, graphs with external ghosts are included to remove the unphysical polarisations.
\begin{table}[tb]
\centering
\setlength{\tabcolsep}{16pt}
\begin{tabular}{c c c c}
\toprule
$\ell$ & $\partonQuark$ & $\partonGluon$ & $\partonCharm$ \\
\midrule
0 & 2 & -- & -- \\
1 & 8 & 12 & -- \\
2 & 128 & 186 & 12 \\
\bottomrule
\end{tabular}
\caption{\small Number of graphs contributing to the forward amplitude at $\ell$ loops for an external quark $\partonQuark$, gluon $\partonGluon$ and ghost $\partonCharm$. A graph is counted once for each assignment of either a light flavour or a heavy flavour to its closed quark loops. The counts include the production of both the heavy quark and the heavy antiquark and are the same for every combination of the currents.}
\label{tab:graphs}
\end{table}

Once the Dirac traces are evaluated and the colour and flavour factors are stripped off, the amplitude contains tensor integrals.
For the symmetric part, from which $F_1$, $F_2$, $F_4$ and $F_5$ follow, we perform a Passarino--Veltman reduction~\cite{Passarino:1978jh}.
Here the current indices are carried by no loop momentum, by one or by two.
The integrated tensors depend on $\hat{p}$ and $q$ alone, which allows the loop momenta to be replaced under the integral by combinations of $\hat{p}$, $q$ and the metric tensor~\cite{Goode:2024cfy}
\begin{align}
\label{eq:rankOne}
\strutTwo k_i^\mu &\to \tau^{(1,1)}_i\, \hat{p}^\mu + \tau^{(1,2)}_i\, q^\mu \comma\\
\label{eq:rankTwo}
\strutTwo k_i^{(\mu} k_j^{\nu)} &\to \tau^{(2,1)}_{ij}\, g^{\mu\nu} + \tau^{(2,2)}_{ij}\, \hat{p}^\mu \hat{p}^\nu + \tau^{(2,3)}_{ij}\, q^\mu q^\nu + \tau^{(2,4)}_{ij}\, \hat{p}^{(\mu} q^{\nu)} \stop
\end{align}
To determine the coefficients, we contract both sides with the external momenta and with the metric tensor,
\begin{align}
\label{eq:rankOneP}
\strutThree \tau^{(1,1)}_i &= \frac{\dotProduct{k_i}{q}}{\dotProduct{\hat{p}}{q}} + \QSquared\, \frac{\dotProduct{k_i}{\hat{p}}}{\dotProduct[2]{\hat{p}}{q}} \comma\\
\strutThree \tau^{(1,2)}_i &= \frac{\dotProduct{k_i}{\hat{p}}}{\dotProduct{\hat{p}}{q}} \comma\\
\strutThree \tau^{(2,1)}_{ij} &= \frac{1}{\dim - 2} \Big( \dotProduct{k_i}{k_j} - \tau^{(1,1)}_i\, \dotProduct{k_j}{\hat{p}} - \tau^{(1,2)}_i\, \dotProduct{k_j}{q} \Big) \comma\\
\strutThree \tau^{(2,2)}_{ij} &= \tau^{(1,1)}_i \tau^{(1,1)}_j - \QSquared\, \frac{\tau^{(2,1)}_{ij}}{\dotProduct[2]{\hat{p}}{q}} \comma\\
\strutThree \tau^{(2,3)}_{ij} &= \tau^{(1,2)}_i \tau^{(1,2)}_j \comma\\
\label{eq:rankTwoSymmetric}
\strutThree \tau^{(2,4)}_{ij} &= \tau^{(1,1)}_i \tau^{(1,2)}_j + \tau^{(1,2)}_i \tau^{(1,1)}_j - 2\, \frac{\tau^{(2,1)}_{ij}}{\dotProduct{\hat{p}}{q}} \stop
\end{align}
The antisymmetric part, which contains $F_3$, requires no tensor reduction, since it can be projected out directly with
\begin{equation}
\label{eq:projectorThree}
\mathcal{P}_3^{\mu\nu} = \frac{2i}{(\dim - 2)(\dim - 3)\, \dotProduct{\hat{p}}{q}}\, \leviCivita^{\mu\nu\alpha\beta}\, q_\alpha \hat{p}_\beta \comma
\end{equation}
normalised such that $\mathcal{P}_3^{\mu\nu} W_{\mu\nu} = F_3$.
In this contraction, the product of the two Levi-Civita tensors reduces to scalar products.
The forward-scattering amplitude is thereby decomposed in the same way as the hadronic tensor in Eq.~\eqref{eq:fiveStructureFunctions},
\begin{equation}
\label{eq:amplitudeDecomposition}
T^{\parton}_{\mu\nu} = -g_{\mu\nu}\, T_{1,\parton} + \frac{\hat{p}_\mu \hat{p}_\nu}{\dotProduct{\hat{p}}{q}}\, T_{2,\parton} - i\, \leviCivita_{\mu\nu\alpha\beta}\, \frac{q^\alpha \hat{p}^\beta}{2\, \dotProduct{\hat{p}}{q}}\, T_{3,\parton} + \frac{q_\mu q_\nu}{\dotProduct{\hat{p}}{q}}\, T_{4,\parton} + \frac{\hat{p}_{(\mu} q_{\nu)}}{\dotProduct{\hat{p}}{q}}\, T_{5,\parton} \comma
\end{equation}
where each invariant $T_{i,\parton}$ is a sum of scalar integrals with coefficients that are rational in $\ep$, $\dotProduct{\hat{p}}{q}$, $\qSquared$ and $\mSquared$.

The second setup relies on \textsc{Qgraf}~\cite{Nogueira:1991ex} for the graph generation and on \textsc{Anatar}~\cite{Duhr:2025oil}, based on \textsc{Form}, for the computation of the amplitudes.
Instead of performing a a tensor reduction, we contract the amplitude with $\dim$-dimensional projectors onto the symmetric tensor structures of Eq.~\eqref{eq:fiveStructureFunctions}, obtained by inverting the matrix of their mutual contractions.
For a massless parton, they read
\begin{align}
\label{eq:DISProjectors}
\strutFour \mathcal{P}_1^{\mu\nu} &= -\frac{1}{\dim - 2} \left( g^{\mu\nu} - \frac{2\, \hat{p}^{(\mu} q^{\nu)}}{\dotProduct{\hat{p}}{q}} + \frac{\qSquared\, \hat{p}^\mu \hat{p}^\nu}{\dotProduct[2]{\hat{p}}{q}} \right) \comma\\
\label{eq:DISProjectorsTwo}
\strutFour \mathcal{P}_2^{\mu\nu} &= \frac{1}{(\dim - 2)\, \dotProduct{\hat{p}}{q}} \bigg( \qSquared\, g^{\mu\nu} + (\dim - 2)\, q^\mu q^\nu - 2(\dim - 1)\, \frac{\qSquared\, \hat{p}^{(\mu} q^{\nu)}}{\dotProduct{\hat{p}}{q}}
+ (\dim - 1)\, \frac{q^{4}\, \hat{p}^\mu \hat{p}^\nu}{\dotProduct[2]{\hat{p}}{q}} \bigg) \comma\\
\label{eq:DISProjectorsFour}
\strutFour \mathcal{P}_4^{\mu\nu} &= \frac{\hat{p}^\mu \hat{p}^\nu}{\dotProduct{\hat{p}}{q}} \comma\\
\label{eq:DISProjectorsFive}
\strutFour \mathcal{P}_5^{\mu\nu} &= -\frac{2}{\dim - 2} \left( g^{\mu\nu} - \dim\, \frac{\hat{p}^{(\mu} q^{\nu)}}{\dotProduct{\hat{p}}{q}} + (\dim - 1)\, \frac{\qSquared\, \hat{p}^\mu \hat{p}^\nu}{\dotProduct[2]{\hat{p}}{q}} \right) \comma\\
\label{eq:DISProjectorsL}
\strutFour \mathcal{P}_L^{\mu\nu} &= \mathcal{P}_2^{\mu\nu} + \frac{\qSquared}{\dotProduct{\hat{p}}{q}}\, \mathcal{P}_1^{\mu\nu} \comma
\end{align}
normalised such that $\mathcal{P}_i^{\mu\nu} W_{\mu\nu} = F_i$ for $i \in \set{1, 2, 4, 5, L}$.
Together with $\mathcal{P}_3^{\mu\nu}$ of Eq.~\eqref{eq:projectorThree}, they map the amplitude directly onto scalar integrals.
\subsection{Unitarity Cuts}
\label{subsec:unitarityCuts}
\begin{figure}[tb]
\centering
\definecolor{plotblue}{HTML}{2166AC}
\tikzset{
leg/.style={thick, ->, >=stealth},
massless/.style={thin},
massive/.style={line width=2pt, plotblue},
vertex/.style={circle, fill, inner sep=1.2pt}
}
\newcommand{\partialFractionGraph}[1]{
\begin{tikzpicture}[scale=0.46, baseline=(current bounding box.center)]
\coordinate (A) at (0,0);
\coordinate (B) at (0,2);
\coordinate (C) at (2,2);
\coordinate (D) at (2,0);
\coordinate (AB) at (0,1);
\coordinate (BC) at (1,2);
\coordinate (CD) at (2,1);
\coordinate (DA) at (1,0);
#1
\end{tikzpicture}
}
\begin{tabular}{@{}c@{\,}c@{\,}c@{\,}c@{\,}c@{\,}c@{\,}c@{\,}c@{\,}c@{\,}c@{}}
$2\, \dotProduct{\hat{p}}{q}$ &
\partialFractionGraph{
\draw[massless] (D) -- (A) -- (B);
\draw[massive] (B) -- (C) -- (D);
\draw[leg] (-0.8,0) -- (A) node[at start, left, inner sep=1.5pt] {$\hat{p}$};
\draw[leg] (-0.8,2) -- (B) node[at start, left, inner sep=1.5pt] {$q$};
\draw[leg] (C) -- (2.8,2) node[at end, right, inner sep=1.5pt] {$\hat{p}$};
\draw[leg] (D) -- (2.8,0) node[at end, right, inner sep=1.5pt] {$q$};
\foreach \v in {A,B,C,D} \node[vertex] at (\v) {};
}
& $=$ &
\partialFractionGraph{
\draw[massless] (D) -- (A) -- (BC);
\draw[massive] (BC) -- (D);
\draw[leg] (-0.8,0) -- (A) node[at start, left, inner sep=1.5pt] {$\hat{p}$};
\draw[leg] (0.3,2.8) -- (BC) node[at start, above, inner sep=1.5pt] {$q$};
\draw[leg] (BC) -- (1.7,2.8) node[at end, above, inner sep=1.5pt] {$\hat{p}$};
\draw[leg] (D) -- (2.8,0) node[at end, right, inner sep=1.5pt] {$q$};
\foreach \v in {A,BC,D} \node[vertex] at (\v) {};
}
& $-$ &
\partialFractionGraph{
\draw[massless] (CD) -- (A) -- (B);
\draw[massive] (B) -- (CD);
\draw[leg] (-0.8,0) -- (A) node[at start, left, inner sep=1.5pt] {$\hat{p}$};
\draw[leg] (-0.8,2) -- (B) node[at start, left, inner sep=1.5pt] {$q$};
\draw[leg] (CD) -- (2.8,2.2) node[at end, right, inner sep=1.5pt] {$\hat{p}$};
\draw[leg] (CD) -- (2.8,-0.2) node[at end, right, inner sep=1.5pt] {$q$};
\foreach \v in {A,B,CD} \node[vertex] at (\v) {};
}
& $-$ &
\partialFractionGraph{
\draw[massless] (D) -- (AB);
\draw[massive] (AB) -- (C) -- (D);
\draw[leg] (-0.8,-0.2) -- (AB) node[at start, left, inner sep=1.5pt] {$\hat{p}$};
\draw[leg] (-0.8,2.2) -- (AB) node[at start, left, inner sep=1.5pt] {$q$};
\draw[leg] (C) -- (2.8,2) node[at end, right, inner sep=1.5pt] {$\hat{p}$};
\draw[leg] (D) -- (2.8,0) node[at end, right, inner sep=1.5pt] {$q$};
\foreach \v in {AB,C,D} \node[vertex] at (\v) {};
}
& $+$ &
\partialFractionGraph{
\draw[massless] (DA) -- (B);
\draw[massive] (B) -- (C) -- (DA);
\draw[leg] (0.3,-0.8) -- (DA) node[at start, below, inner sep=1.5pt] {$\hat{p}$};
\draw[leg] (-0.8,2) -- (B) node[at start, left, inner sep=1.5pt] {$q$};
\draw[leg] (C) -- (2.8,2) node[at end, right, inner sep=1.5pt] {$\hat{p}$};
\draw[leg] (DA) -- (1.7,-0.8) node[at end, below, inner sep=1.5pt] {$q$};
\foreach \v in {DA,B,C} \node[vertex] at (\v) {};
}
\end{tabular}
\caption{\small Partial fractioning of the one-loop box of the gluon channel into four triangles by the relation of Eq.~\eqref{eq:partialFractionExample}. Thick blue lines are heavy-quark propagators, thin black lines massless ones, and the contracted edge of each triangle is the propagator that has cancelled.}
\label{fig:partialFraction}
\end{figure}
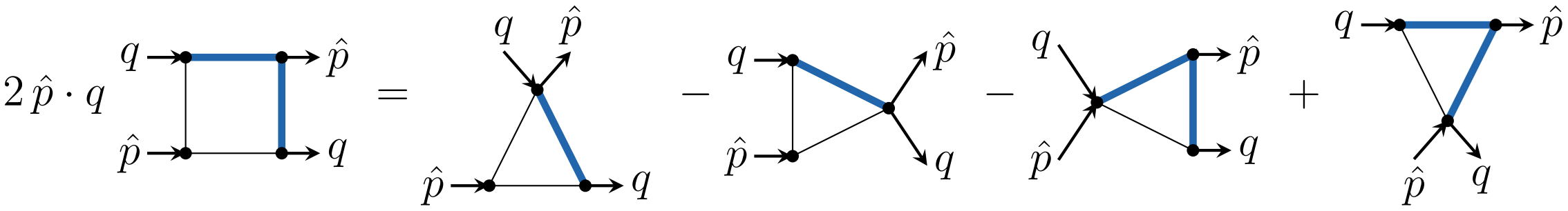

With each edge $e$ of a graph, we associate a momentum $q_e$, which is a linear combination of the loop momenta $k_i$ and the external momenta $\hat{p}$ and $q$, and a mass $m_e \in \set{0, m}$, such that its propagator is
\begin{equation}
\label{eq:inversePropagator}
\frac{1}{\propagator_\mathrm{F}(q_e, m_e)} = \frac{1}{q_e^2 - m_e^2 + i0} \stop
\end{equation}
Before any cut is taken, the integrand of every graph is simplified by partial fractioning.
This step commutes with taking the discontinuity, since the latter is linear.
With only two independent external momenta, the inverse propagators of a graph are in general not linearly independent, and there are relations such as
\begin{equation}
\label{eq:propagatorRelation}
\sum_e c_e\, \propagator_\mathrm{F}(q_e, m_e) = c_0 \neq 0 \comma
\end{equation}
with coefficients $c_e$ and $c_0$ that depend only on $\dotProduct{\hat{p}}{q}$, $\qSquared$ and $\mSquared$.
Each such relation yields an identity,
\begin{equation}
\label{eq:partialFractionStep}
\prod_e \frac{1}{\propagator_\mathrm{F}(q_e, m_e)} = \sum_{e'} \frac{c_{e'}}{c_0} \prod_{e \neq e'} \frac{1}{\propagator_\mathrm{F}(q_e, m_e)} \comma
\end{equation}
which removes one propagator from every term.
In the one-loop box in the gluon channel, for instance, the relation
\begin{equation}
\label{eq:partialFractionExample}
\propagator_\mathrm{F}(k + \hat{p} + q, m) - \propagator_\mathrm{F}(k + q, m) - \propagator_\mathrm{F}(k + \hat{p}, 0) + \propagator_\mathrm{F}(k, 0) = 2\, \dotProduct{\hat{p}}{q} \comma
\end{equation}
decomposes the box into four triangles (Fig.~\ref{fig:partialFraction}).
The procedure is iterated until the propagators of every term are linearly independent, and scaleless integrals~\cite{Lee:2013hzt} are dropped.

\begin{figure}[t]
\centering
\tikzset{
leg/.style={thick, ->, >=stealth},
prop/.style={thick},
dropped/.style={thick, dashed},
vertex/.style={circle, fill, inner sep=1.2pt}
}
\begin{tabular}{C C C C}
\begin{tikzpicture}[scale=0.58, baseline=(current bounding box.center)]
\coordinate (A) at (0,0);
\coordinate (B) at (0,2);
\coordinate (C) at (1.6,1);
\coordinate (D) at (3.0,1);
\draw[prop] (A) -- (B) -- (C) -- (A);
\draw[dropped] (C) -- (D);
\draw[leg] (-1.2,0) -- (A) node[midway, below] {$\hat{p}$};
\draw[leg] (-1.2,2) -- (B) node[midway, above] {$q$};
\draw[leg] (D) -- (4.0,2) node[midway, above] {$q$};
\draw[leg] (D) -- (4.0,0) node[midway, below] {$\hat{p}$};
\foreach \v in {A,B,C,D} \node[vertex] at (\v) {};
\end{tikzpicture}
&
\begin{tikzpicture}[scale=0.58, baseline=(current bounding box.center)]
\coordinate (v1) at (0,0);
\coordinate (v2) at (0,2);
\coordinate (v3) at (1.6,2);
\coordinate (v5) at (1.6,0);
\coordinate (v4) at (3.2,2);
\coordinate (v6) at (3.2,0);
\draw[prop] (v1) -- (v2) -- (v3) -- (v4);
\draw[prop] (v1) -- (v5) -- (v6);
\draw[prop] (v4) -- (v5);
\draw[prop] (v3) -- (v6);
\draw[leg] (-1.2,0) -- (v1) node[midway, below] {$\hat{p}$};
\draw[leg] (-1.2,2) -- (v2) node[midway, above] {$q$};
\draw[leg] (v4) -- (4.4,2) node[midway, above] {$q$};
\draw[leg] (v6) -- (4.4,0) node[midway, below] {$\hat{p}$};
\foreach \v in {v1,v2,v3,v4,v5,v6} \node[vertex] at (\v) {};
\end{tikzpicture}
&
\begin{tikzpicture}[scale=0.58, baseline=(current bounding box.center)]
\coordinate (v1) at (0,0);
\coordinate (v2) at (0,2);
\coordinate (v3) at (1.6,2);
\coordinate (v6) at (1.6,0);
\coordinate (v4) at (3.2,2);
\coordinate (v5) at (3.2,0);
\draw[prop] (v1) -- (v2) -- (v3) -- (v4) -- (v5) -- (v6) -- (v1);
\draw[prop] (v3) -- (v6);
\draw[leg] (-1.2,0) -- (v1) node[midway, below] {$\hat{p}$};
\draw[leg] (-1.2,2) -- (v2) node[midway, above] {$q$};
\draw[leg] (v4) -- (4.4,2) node[midway, above] {$q$};
\draw[leg] (v5) -- (4.4,0) node[midway, below] {$\hat{p}$};
\foreach \v in {v1,v2,v3,v4,v5,v6} \node[vertex] at (\v) {};
\end{tikzpicture}
&
\begin{tikzpicture}[scale=0.58, baseline=(current bounding box.center)]
\coordinate (vd) at (0,0);
\coordinate (vc) at (0,2);
\coordinate (vb) at (1.6,2);
\coordinate (va) at (1.6,0);
\coordinate (vf) at (3.2,2);
\coordinate (ve) at (3.2,0);
\draw[prop] (vd) -- (vc) -- (vb) -- (vf) -- (ve) -- (va) -- (vd);
\draw[prop] (vb) -- (va);
\draw[leg] (-1.2,0) -- (vd) node[midway, below] {$\hat{p}$};
\draw[leg] (-1.2,2) -- (vc) node[midway, above] {$q$};
\draw[leg] (vf) -- (4.4,2) node[midway, above] {$\hat{p}$};
\draw[leg] (ve) -- (4.4,0) node[midway, below] {$q$};
\foreach \v in {va,vb,vc,vd,ve,vf} \node[vertex] at (\v) {};
\end{tikzpicture}
\\
$\basis_{1,1}$ & $\basis_{2,1}$ & $\basis_{2,2}$ & $\basis_{2,3}$
\end{tabular}
\caption{\small The routings of Eqs.~\eqref{eq:routings}--\eqref{eq:routingsLast} as forward-scattering graphs. The dashed line of $\basis_{1,1}$ carries the constant momentum $\hat{p} + q$ and is not part of the routing.}
\label{fig:routings}
\end{figure}
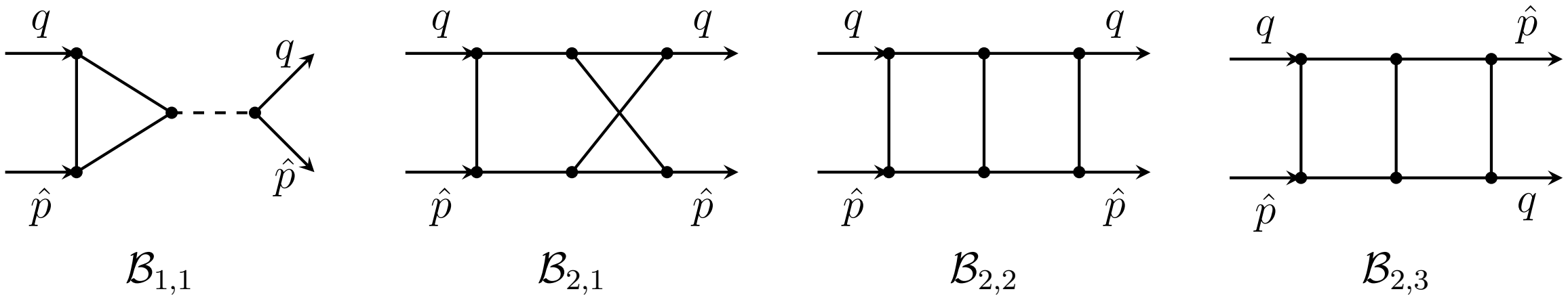

Next, the propagator products are mapped onto a minimal set of integral families, first without and then with masses.
The momentum routings can be derived from the massless problem by cutting and gluing~\cite{Baikov:2010hf,Klann:2026zuu}.
Gluing the incoming parton to the outgoing parton turns every forward graph with $\ell$ loops into a propagator graph with $\ell + 1$ loops and external momentum $q$ for which the integral families are known~\cite{Gorishnii:1989gt,Ruijl:2017cxj}.
Conversely, setting the momentum of one line of such a family equal to $\hat{p}$ opens it into the two external partons and yields a candidate routing.
From these candidates, an exact set cover selects the smallest set that contains all massless propagator products.
Whether a product is contained in a candidate, up to a shift of the loop momenta, is decided with \textsc{Feynson}~\cite{Maheria:2022dsq}.
Candidates that differ only by sign reversals of $\hat{p}$ and $q$, under which an integral $I(\hat{p}, q)$ transforms as
\begin{equation}
\label{eq:parityTransformation}
I(\sigma_p\, \hat{p}, \sigma_q\, q) = I(\hat{p}, q)\big|_{\bjorkenInv \to \sigma_p \sigma_q\, \bjorkenInv} \comma \qquad \sigma_p, \sigma_q \in \set{+1, -1} \comma
\end{equation}
are identified leaving the routings $\basis_{\ell,I}$ with the momenta
\begin{align}
\label{eq:routings}
\strutTwo \basis_{1,1} &= \set{ k_1,\; k_1 + q,\; k_1 - \hat{p} } \comma\\
\strutTwo \basis_{2,1} &= \set{ k_1,\; k_1 - \hat{p},\; k_1 + q,\; k_2,\; k_2 + q,\; k_1 - k_2,\; k_1 - k_2 - \hat{p} } \comma\\
\strutTwo \basis_{2,2} &= \set{ k_1,\; k_1 - \hat{p},\; k_1 + q,\; k_2,\; k_2 - \hat{p},\; k_2 + q,\; k_1 - k_2 } \comma\\
\label{eq:routingsLast}
\strutTwo \basis_{2,3} &= \set{ k_1,\; k_1 + q,\; k_1 + \hat{p} + q,\; k_2,\; k_2 + q,\; k_2 + \hat{p} + q,\; k_1 + k_2 + \hat{p} + q } \comma
\end{align}
shown in Fig.~\ref{fig:routings}.
Each routing is complete, with as many propagators as there are scalar products involving the loop momenta.
Whilst $\basis_{2,1}$ is non-planar, $\basis_{2,2}$ and $\basis_{2,3}$ are planar double boxes.

These routings are then dressed with masses.
A binary string $b = b_1 \dots b_n$ assigns the masses $m_j = b_j\, m$ to the $n$ propagators of a routing and defines the family $\basis_{\ell,I;b}$.
With \textsc{Feynson}, every propagator product, including its masses, is compared with these families by bringing their Symanzik polynomials into a canonical form.
A second exact set cover selects the smallest sets $\basis_\ell$ of families at $\ell$ loops that contain all propagator products,
\begin{align}
\label{eq:familyCover}
\strutTwo \basis_1 &= \set{ \basis_{1,1;101},\; \basis_{1,1;010} } \comma\\
\label{eq:familyCoverTwoLoop}
\strutTwo \basis_2 &= \big\{ \basis_{2,1;0010100},\; \basis_{2,1;1101000},\; \basis_{2,2;0010010},\; \basis_{2,2;1101100},
\basis_{2,3;1001001},\; \basis_{2,3;0111000} \big\} \stop
\end{align}
Every invariant of the amplitude can thus be expressed as a linear combination of the scalar integrals
\begin{equation}
\label{eq:scalarIntegrals}
\basis_{\ell,I;b}(\nu_1, \dots, \nu_n) = \int \prod_{i = 1}^{\ell} \dd[\dim]{k_i}\, \prod_{j = 1}^{n} \frac{1}{\propagator_\mathrm{F}(q_j, m_j)^{\nu_j}}
\end{equation}
of these families, with propagator powers $\nu_j$ that are negative for numerators.

By the optical theorem, the partonic cross section is obtained from the discontinuity of the forward amplitude. The Cutkosky rules~\cite{Cutkosky:1960sp,Veltman:1963th,tHooft:1973wag} express this discontinuity as a sum over all cuts of the corresponding graphs, with every cut propagator replaced by its on-shell delta function,
\begin{equation}
\label{eq:cutPropagator}
\frac{1}{\propagator_\mathrm{C}(q_e, m_e)} = -2\pi i\, \theta(q_e^0)\, \delta\big( q_e^2 - m_e^2 \big) \stop
\end{equation}
A cut divides the vertices of a graph into two connected subgraphs, one containing the incoming and the other the outgoing external legs, of which the latter is complex conjugated.
As the charged current turns a massless quark into a heavy quark, every cut contains one or three heavy quarks.

Two types of cuts deserve special attention.
First, cuts through a self-energy insertion on an external line would put a raised propagator on shell.
They are accounted for by the on-shell wave-function renormalisation constants of Sec.~\ref{subsec:methodRenormalisation} and are therefore discarded.
Second, the cut through a single edge, the bridge that carries $\hat{p} + q$, gives the virtual contributions, in which the heavy quark is the only final-state particle.
These sit at $\bjorkenInv = 1 + \XOne$, and their loop integrals depend on $\XOne$ alone.
All other cuts give the real contributions.

In the reduction, cut propagators are treated like ordinary ones~\cite{Anastasiou:2002yz}.
They obey the same integration-by-parts relations~\cite{Chetyrkin:1981qh,Laporta:2000dsw}, whilst integrals in which a cut propagator appears with a non-positive power vanish.
Each cut of a family defines a cut family, labelled by a second binary string in the superscript, which identifies the cut propagators.
At one loop, the contributions with a heavy quark and a massless parton in the final state belong to
\begin{align}
\label{eq:oneLoopCutFamilies}
\strutTwo \basis_{1,1;101}^{011} &= \set{ \propagator_\mathrm{F}(k_1, m),\; \propagator_\mathrm{C}(k_1 + q, 0),\; \propagator_\mathrm{C}(k_1 - \hat{p}, m) } \comma\\
\label{eq:oneLoopCutFamiliesTwo}
\strutTwo \basis_{1,1;010}^{011} &= \set{ \propagator_\mathrm{F}(k_1, 0),\; \propagator_\mathrm{C}(k_1 + q, m),\; \propagator_\mathrm{C}(k_1 - \hat{p}, 0) } \stop
\end{align}
The cut families at each loop order are reduced together using \textsc{Kira}~\cite{Klappert:2020nbg,Lange:2025fba}, with the cut propagators declared as such, so that symmetries between the families are identified during the reduction.
We list the resulting numbers of cut families and master integrals in Tab.~\ref{tab:systems}.
\relax\space
\subsection{Differential Equations}
\label{subsec:differentialEquations}

\begin{table}[h]
\centering
\setlength{\tabcolsep}{12pt}
\begin{tabular}{c c c c c c}
\toprule
$\ell$ & shell & final state & cut families & master integrals & kernels \\
\midrule
\multirow{2}{*}{1} & virtual & $\mathrm{Q}$ & 2 & 2 & 2 \\
\cmidrule{2-6}
& real & $\mathrm{Q}\,\mathrm{p}$ & 2 & 2 & 3 \\
\midrule
\multirow{4}{*}{2} & virtual & $\mathrm{Q}$ & 5 & 18 & 4 \\
\cmidrule{2-6}
& \multirow{3}{*}{real} & $\mathrm{Q}\,\mathrm{p}$ & 10 & 28 & \multirow{3}{*}{39} \\
& & $\mathrm{Q}\,\mathrm{p}\,\mathrm{p}$ & 15 & 30 & \\
& & $\mathrm{Q}\,\mathrm{Q}\,\bar{\mathrm{Q}}$ & 1 & 12 & \\
\bottomrule
\end{tabular}
\caption{\small
Systems of differential equations at $\ell$ loops, together with the corresponding final states, the numbers of cut families and master integrals, and the number of kernels in the $\ep$-factorised connection of each system. Here, $\mathrm{Q}$ denotes the heavy quark and $\mathrm{p}$ a massless parton. The kernels of each real system are common to all its final states.
}
\label{tab:systems}
\end{table}

By Euler's theorem for homogeneous functions, the master integrals depend on $\QSquared$ only through an overall power.
We may therefore work in the chart $\QSquared = 1$, where they are functions of $\bjorkenInv$ and $\XOne$.
The master integrals $\vec{\master}$ at each loop order and for each shell, virtual or real, satisfy a closed system of differential equations, giving rise to the four systems as listed in Tab.~\ref{tab:systems}.
Those of the real shell depend on $\bjorkenInv$ and $\XOne$ in the physical region $\XOne > 0$, $\bjorkenInv \geq 1 + \XOne$, whilst those of the virtual shell depend on $\XOne$ alone.

The differential equations~\cite{Kotikov:1990kg,Remiddi:1997ny,Gehrmann:1999as} in $\bjorkenInv$ and $\XOne$ are derived with \textsc{LiteRed}~\cite{Lee:2012cn,Lee:2013mka}, and the differentiated integrals are reduced with \textsc{Kira} yielding
\begin{align}
\label{eq:differentialSystem}
\strutThree \pdv{\bjorkenInv} \vec{\master} &= \systemMatrix_\bjorkenInv(\bjorkenInv, \XOne, \ep)\, \vec{\master} \comma\\
\label{eq:differentialSystemXi}
\strutThree \pdv{\XOne} \vec{\master} &= \systemMatrix_\XOne(\bjorkenInv, \XOne, \ep)\, \vec{\master} \comma
\end{align}
with matrices $\systemMatrix_\bjorkenInv$ and $\systemMatrix_\XOne$ that are rational in $\bjorkenInv$, $\XOne$ and $\ep$.
We order the master integrals by the number of propagators, their family and their sector, the latter being defined by the set of propagators with positive powers. This ordering makes both matrices block lower-triangular. As a first check, we have verified analytically that each two-variable system satisfies the integrability condition
\begin{equation}
\label{eq:integrability}
\partial_\XOne \systemMatrix_\bjorkenInv - \partial_\bjorkenInv \systemMatrix_\XOne + \big[ \systemMatrix_\bjorkenInv, \systemMatrix_\XOne \big] = 0 \stop
\end{equation}
\subsection{\texorpdfstring{$\ep$-Factorised Form}{Epsilon-Factorised Form}}
\label{subsec:canonicalForm}
As the matrices in Eqs.~\eqref{eq:differentialSystem} and~\eqref{eq:differentialSystemXi} are rational functions of $\ep$, the systems mix all orders in $\ep$, and solving them would require the simultaneous expansion of all master integral.
This difficulty disappears in a suitable basis.
We therefore change to a new basis of master integrals $\vec{\masterCanonical} = \basisChange\, \vec{\master}$, with a matrix $\basisChange$ that is rational in $\ep$ and, apart from the elliptic sector and its couplings, algebraic in $\bjorkenInv$ and $\XOne$. In this basis, all systems take the canonical, $\ep$-factorised form~\cite{Henn:2013pwa},
\begin{equation}
\label{eq:canonical}
\dd{\vec{\masterCanonical}} = \ep\, \connection\, \vec{\masterCanonical} \stop
\end{equation}
Here the connection $\connection$ no longer depends on $\ep$, so that the solution can be obtained order by order in $\ep$ in terms of iterated integrals over its kernels.
We construct $\basisChange$ in two steps, proceeding sector by sector, starting from the lowest sectors.

In the first step, the diagonal blocks are brought into this form by analysing the integrands.
To this end, we write each candidate integral in the loop-by-loop Baikov representation~\cite{Baikov:1996iu,Frellesvig:2017aai} and make an ansatz for its numerator in terms of the inverse propagators and the irreducible scalar products.
Its coefficients are constrained by requiring the integrand to have only logarithmic singularities with constant leading singularities~\cite{Arkani-Hamed:2010pyv,Henn:2013pwa,Gehrmann:2026mln}.
Candidates found in $2 - 2\ep$ dimensions are raised to $4 - 2\ep$ dimensions by dimensional-shift relations~\cite{Tarasov:1996br,Lee:2009dh}.
Normalising each integral to unit leading singularity introduces the five square roots
\begin{align}
\label{eq:roots}
\strutTwo \squareRoot_{1,\pm} &= \sqrt{(\bjorkenInv \pm 2\XOne)^2 + 4\XOne} \comma\\
\strutTwo \squareRoot_{2,\pm} &= \sqrt{(1 \pm \bjorkenInv - \XOne)^2 + 4\XOne} \comma\\
\label{eq:rootsLast}
\strutTwo \squareRoot_{3} &= \sqrt{(1 + \XOne)\,\bjorkenInv\,(\bjorkenInv + \XOne\bjorkenInv - 4\XOne)} \comma
\end{align}
where the two members of each pair are related by the transformation $\bjorkenInv \to -\bjorkenInv$ of Eq.~\eqref{eq:parityTransformation}.

In the second step, the off-diagonal blocks are treated with the method of~\cite{Dlapa:2022wdu}.
Each master integral is shifted by integrals of its subsectors with algebraic coefficients, which are fixed by requiring the remaining terms to be $\ep$-factorised as well.

Only one sector requires more than the integrand analysis, namely the equal-mass sunrise of the three-heavy-quark final state, which is elliptic.
For this sector, we construct the Wronskian matrix from the period and its derivative, split it into its semisimple and unipotent parts~\cite{Gorges:2023zgv} and rotate by the inverse of the semisimple part.
This rotation requires one additional transcendental function, which we introduce in Sec.~\ref{subsec:ellipticSector}.

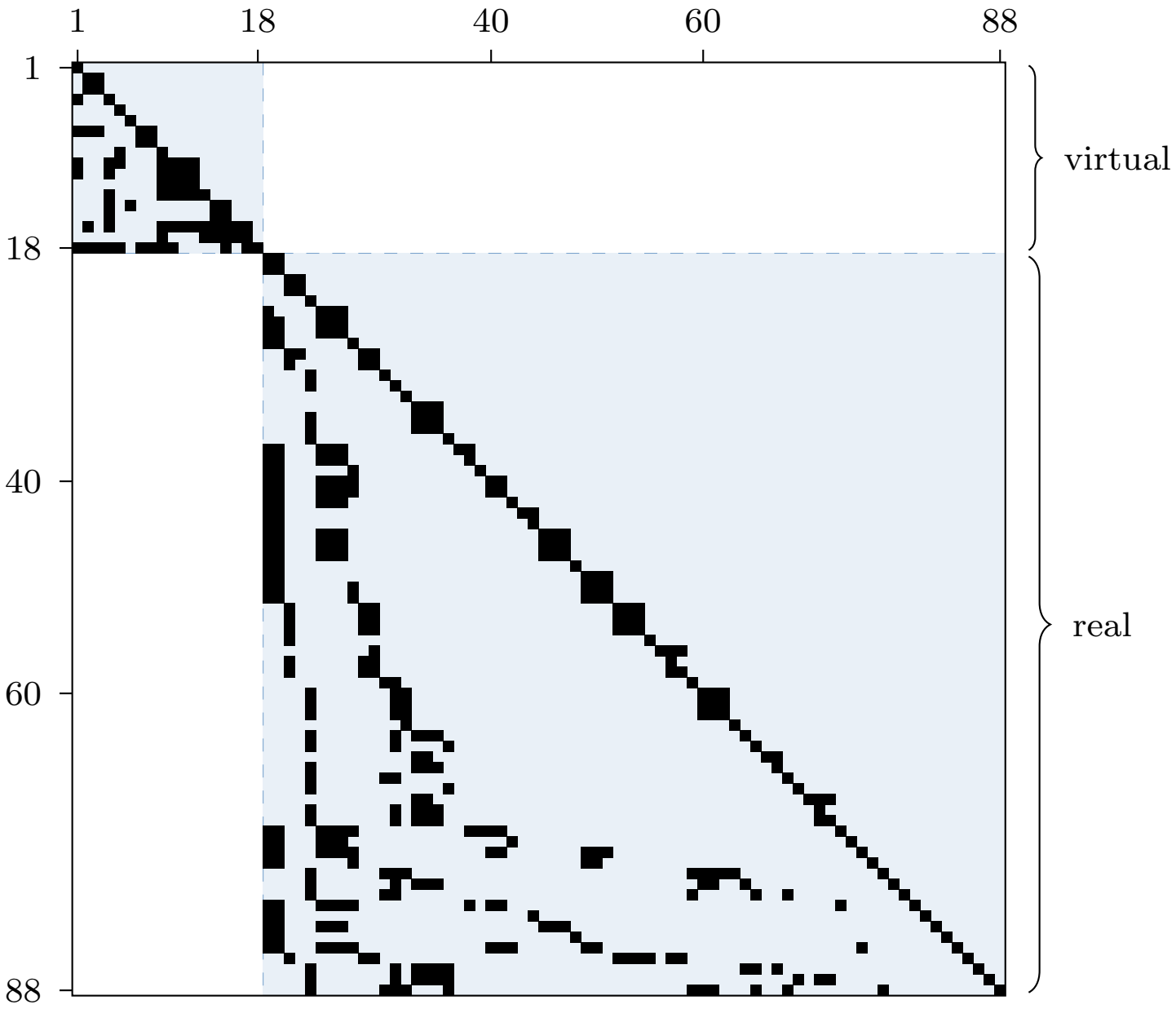
\begin{figure}[tb]
\centering
\definecolor{plotblue}{HTML}{2166AC}
\begin{tikzpicture}[x=0.086cm, y=-0.086cm]
\fill[plotblue!10] (0,0) rectangle (18,18);
\fill[plotblue!10] (18,18) rectangle (88,88);
\draw[plotblue!60, dashed, very thin] (18,0) -- (18,88);
\draw[plotblue!60, dashed, very thin] (0,18) -- (88,18);
\fill[black] (0,0) rectangle (1,1);
\fill[black] (1,1) rectangle (2,2);
\fill[black] (2,1) rectangle (3,2);
\fill[black] (1,2) rectangle (2,3);
\fill[black] (2,2) rectangle (3,3);
\fill[black] (0,3) rectangle (1,4);
\fill[black] (3,3) rectangle (4,4);
\fill[black] (4,4) rectangle (5,5);
\fill[black] (5,5) rectangle (6,6);
\fill[black] (0,6) rectangle (1,7);
\fill[black] (1,6) rectangle (2,7);
\fill[black] (2,6) rectangle (3,7);
\fill[black] (6,6) rectangle (7,7);
\fill[black] (7,6) rectangle (8,7);
\fill[black] (6,7) rectangle (7,8);
\fill[black] (7,7) rectangle (8,8);
\fill[black] (4,8) rectangle (5,9);
\fill[black] (8,8) rectangle (9,9);
\fill[black] (0,9) rectangle (1,10);
\fill[black] (3,9) rectangle (4,10);
\fill[black] (4,9) rectangle (5,10);
\fill[black] (8,9) rectangle (9,10);
\fill[black] (9,9) rectangle (10,10);
\fill[black] (10,9) rectangle (11,10);
\fill[black] (11,9) rectangle (12,10);
\fill[black] (0,10) rectangle (1,11);
\fill[black] (3,10) rectangle (4,11);
\fill[black] (8,10) rectangle (9,11);
\fill[black] (9,10) rectangle (10,11);
\fill[black] (10,10) rectangle (11,11);
\fill[black] (11,10) rectangle (12,11);
\fill[black] (8,11) rectangle (9,12);
\fill[black] (9,11) rectangle (10,12);
\fill[black] (10,11) rectangle (11,12);
\fill[black] (11,11) rectangle (12,12);
\fill[black] (3,12) rectangle (4,13);
\fill[black] (8,12) rectangle (9,13);
\fill[black] (9,12) rectangle (10,13);
\fill[black] (10,12) rectangle (11,13);
\fill[black] (11,12) rectangle (12,13);
\fill[black] (12,12) rectangle (13,13);
\fill[black] (3,13) rectangle (4,14);
\fill[black] (5,13) rectangle (6,14);
\fill[black] (13,13) rectangle (14,14);
\fill[black] (14,13) rectangle (15,14);
\fill[black] (3,14) rectangle (4,15);
\fill[black] (13,14) rectangle (14,15);
\fill[black] (14,14) rectangle (15,15);
\fill[black] (1,15) rectangle (2,16);
\fill[black] (3,15) rectangle (4,16);
\fill[black] (8,15) rectangle (9,16);
\fill[black] (9,15) rectangle (10,16);
\fill[black] (10,15) rectangle (11,16);
\fill[black] (11,15) rectangle (12,16);
\fill[black] (12,15) rectangle (13,16);
\fill[black] (13,15) rectangle (14,16);
\fill[black] (14,15) rectangle (15,16);
\fill[black] (15,15) rectangle (16,16);
\fill[black] (16,15) rectangle (17,16);
\fill[black] (8,16) rectangle (9,17);
\fill[black] (12,16) rectangle (13,17);
\fill[black] (13,16) rectangle (14,17);
\fill[black] (14,16) rectangle (15,17);
\fill[black] (15,16) rectangle (16,17);
\fill[black] (16,16) rectangle (17,17);
\fill[black] (0,17) rectangle (1,18);
\fill[black] (1,17) rectangle (2,18);
\fill[black] (2,17) rectangle (3,18);
\fill[black] (3,17) rectangle (4,18);
\fill[black] (4,17) rectangle (5,18);
\fill[black] (6,17) rectangle (7,18);
\fill[black] (7,17) rectangle (8,18);
\fill[black] (8,17) rectangle (9,18);
\fill[black] (9,17) rectangle (10,18);
\fill[black] (14,17) rectangle (15,18);
\fill[black] (16,17) rectangle (17,18);
\fill[black] (17,17) rectangle (18,18);
\fill[black] (18,18) rectangle (19,19);
\fill[black] (19,18) rectangle (20,19);
\fill[black] (18,19) rectangle (19,20);
\fill[black] (19,19) rectangle (20,20);
\fill[black] (20,20) rectangle (21,21);
\fill[black] (21,20) rectangle (22,21);
\fill[black] (20,21) rectangle (21,22);
\fill[black] (21,21) rectangle (22,22);
\fill[black] (22,22) rectangle (23,23);
\fill[black] (18,23) rectangle (19,24);
\fill[black] (23,23) rectangle (24,24);
\fill[black] (24,23) rectangle (25,24);
\fill[black] (25,23) rectangle (26,24);
\fill[black] (18,24) rectangle (19,25);
\fill[black] (19,24) rectangle (20,25);
\fill[black] (23,24) rectangle (24,25);
\fill[black] (24,24) rectangle (25,25);
\fill[black] (25,24) rectangle (26,25);
\fill[black] (18,25) rectangle (19,26);
\fill[black] (19,25) rectangle (20,26);
\fill[black] (23,25) rectangle (24,26);
\fill[black] (24,25) rectangle (25,26);
\fill[black] (25,25) rectangle (26,26);
\fill[black] (18,26) rectangle (19,27);
\fill[black] (19,26) rectangle (20,27);
\fill[black] (26,26) rectangle (27,27);
\fill[black] (20,27) rectangle (21,28);
\fill[black] (21,27) rectangle (22,28);
\fill[black] (27,27) rectangle (28,28);
\fill[black] (28,27) rectangle (29,28);
\fill[black] (20,28) rectangle (21,29);
\fill[black] (27,28) rectangle (28,29);
\fill[black] (28,28) rectangle (29,29);
\fill[black] (22,29) rectangle (23,30);
\fill[black] (29,29) rectangle (30,30);
\fill[black] (22,30) rectangle (23,31);
\fill[black] (30,30) rectangle (31,31);
\fill[black] (31,31) rectangle (32,32);
\fill[black] (32,32) rectangle (33,33);
\fill[black] (33,32) rectangle (34,33);
\fill[black] (34,32) rectangle (35,33);
\fill[black] (22,33) rectangle (23,34);
\fill[black] (32,33) rectangle (33,34);
\fill[black] (33,33) rectangle (34,34);
\fill[black] (34,33) rectangle (35,34);
\fill[black] (22,34) rectangle (23,35);
\fill[black] (32,34) rectangle (33,35);
\fill[black] (33,34) rectangle (34,35);
\fill[black] (34,34) rectangle (35,35);
\fill[black] (22,35) rectangle (23,36);
\fill[black] (35,35) rectangle (36,36);
\fill[black] (18,36) rectangle (19,37);
\fill[black] (19,36) rectangle (20,37);
\fill[black] (23,36) rectangle (24,37);
\fill[black] (24,36) rectangle (25,37);
\fill[black] (25,36) rectangle (26,37);
\fill[black] (36,36) rectangle (37,37);
\fill[black] (37,36) rectangle (38,37);
\fill[black] (18,37) rectangle (19,38);
\fill[black] (19,37) rectangle (20,38);
\fill[black] (23,37) rectangle (24,38);
\fill[black] (24,37) rectangle (25,38);
\fill[black] (25,37) rectangle (26,38);
\fill[black] (37,37) rectangle (38,38);
\fill[black] (18,38) rectangle (19,39);
\fill[black] (19,38) rectangle (20,39);
\fill[black] (26,38) rectangle (27,39);
\fill[black] (38,38) rectangle (39,39);
\fill[black] (18,39) rectangle (19,40);
\fill[black] (19,39) rectangle (20,40);
\fill[black] (23,39) rectangle (24,40);
\fill[black] (24,39) rectangle (25,40);
\fill[black] (25,39) rectangle (26,40);
\fill[black] (26,39) rectangle (27,40);
\fill[black] (39,39) rectangle (40,40);
\fill[black] (40,39) rectangle (41,40);
\fill[black] (18,40) rectangle (19,41);
\fill[black] (19,40) rectangle (20,41);
\fill[black] (23,40) rectangle (24,41);
\fill[black] (24,40) rectangle (25,41);
\fill[black] (25,40) rectangle (26,41);
\fill[black] (26,40) rectangle (27,41);
\fill[black] (39,40) rectangle (40,41);
\fill[black] (40,40) rectangle (41,41);
\fill[black] (18,41) rectangle (19,42);
\fill[black] (19,41) rectangle (20,42);
\fill[black] (23,41) rectangle (24,42);
\fill[black] (24,41) rectangle (25,42);
\fill[black] (25,41) rectangle (26,42);
\fill[black] (41,41) rectangle (42,42);
\fill[black] (18,42) rectangle (19,43);
\fill[black] (19,42) rectangle (20,43);
\fill[black] (42,42) rectangle (43,43);
\fill[black] (43,42) rectangle (44,43);
\fill[black] (18,43) rectangle (19,44);
\fill[black] (19,43) rectangle (20,44);
\fill[black] (43,43) rectangle (44,44);
\fill[black] (18,44) rectangle (19,45);
\fill[black] (19,44) rectangle (20,45);
\fill[black] (23,44) rectangle (24,45);
\fill[black] (24,44) rectangle (25,45);
\fill[black] (25,44) rectangle (26,45);
\fill[black] (44,44) rectangle (45,45);
\fill[black] (45,44) rectangle (46,45);
\fill[black] (46,44) rectangle (47,45);
\fill[black] (18,45) rectangle (19,46);
\fill[black] (19,45) rectangle (20,46);
\fill[black] (23,45) rectangle (24,46);
\fill[black] (24,45) rectangle (25,46);
\fill[black] (25,45) rectangle (26,46);
\fill[black] (44,45) rectangle (45,46);
\fill[black] (45,45) rectangle (46,46);
\fill[black] (46,45) rectangle (47,46);
\fill[black] (18,46) rectangle (19,47);
\fill[black] (19,46) rectangle (20,47);
\fill[black] (23,46) rectangle (24,47);
\fill[black] (24,46) rectangle (25,47);
\fill[black] (25,46) rectangle (26,47);
\fill[black] (44,46) rectangle (45,47);
\fill[black] (45,46) rectangle (46,47);
\fill[black] (46,46) rectangle (47,47);
\fill[black] (18,47) rectangle (19,48);
\fill[black] (19,47) rectangle (20,48);
\fill[black] (47,47) rectangle (48,48);
\fill[black] (18,48) rectangle (19,49);
\fill[black] (19,48) rectangle (20,49);
\fill[black] (48,48) rectangle (49,49);
\fill[black] (49,48) rectangle (50,49);
\fill[black] (50,48) rectangle (51,49);
\fill[black] (18,49) rectangle (19,50);
\fill[black] (19,49) rectangle (20,50);
\fill[black] (26,49) rectangle (27,50);
\fill[black] (48,49) rectangle (49,50);
\fill[black] (49,49) rectangle (50,50);
\fill[black] (50,49) rectangle (51,50);
\fill[black] (18,50) rectangle (19,51);
\fill[black] (19,50) rectangle (20,51);
\fill[black] (26,50) rectangle (27,51);
\fill[black] (48,50) rectangle (49,51);
\fill[black] (49,50) rectangle (50,51);
\fill[black] (50,50) rectangle (51,51);
\fill[black] (20,51) rectangle (21,52);
\fill[black] (27,51) rectangle (28,52);
\fill[black] (28,51) rectangle (29,52);
\fill[black] (51,51) rectangle (52,52);
\fill[black] (52,51) rectangle (53,52);
\fill[black] (53,51) rectangle (54,52);
\fill[black] (20,52) rectangle (21,53);
\fill[black] (27,52) rectangle (28,53);
\fill[black] (28,52) rectangle (29,53);
\fill[black] (51,52) rectangle (52,53);
\fill[black] (52,52) rectangle (53,53);
\fill[black] (53,52) rectangle (54,53);
\fill[black] (20,53) rectangle (21,54);
\fill[black] (27,53) rectangle (28,54);
\fill[black] (28,53) rectangle (29,54);
\fill[black] (51,53) rectangle (52,54);
\fill[black] (52,53) rectangle (53,54);
\fill[black] (53,53) rectangle (54,54);
\fill[black] (20,54) rectangle (21,55);
\fill[black] (54,54) rectangle (55,55);
\fill[black] (28,55) rectangle (29,56);
\fill[black] (55,55) rectangle (56,56);
\fill[black] (56,55) rectangle (57,56);
\fill[black] (57,55) rectangle (58,56);
\fill[black] (20,56) rectangle (21,57);
\fill[black] (27,56) rectangle (28,57);
\fill[black] (28,56) rectangle (29,57);
\fill[black] (56,56) rectangle (57,57);
\fill[black] (20,57) rectangle (21,58);
\fill[black] (27,57) rectangle (28,58);
\fill[black] (28,57) rectangle (29,58);
\fill[black] (56,57) rectangle (57,58);
\fill[black] (57,57) rectangle (58,58);
\fill[black] (29,58) rectangle (30,59);
\fill[black] (30,58) rectangle (31,59);
\fill[black] (58,58) rectangle (59,59);
\fill[black] (22,59) rectangle (23,60);
\fill[black] (30,59) rectangle (31,60);
\fill[black] (31,59) rectangle (32,60);
\fill[black] (59,59) rectangle (60,60);
\fill[black] (60,59) rectangle (61,60);
\fill[black] (61,59) rectangle (62,60);
\fill[black] (22,60) rectangle (23,61);
\fill[black] (30,60) rectangle (31,61);
\fill[black] (31,60) rectangle (32,61);
\fill[black] (59,60) rectangle (60,61);
\fill[black] (60,60) rectangle (61,61);
\fill[black] (61,60) rectangle (62,61);
\fill[black] (22,61) rectangle (23,62);
\fill[black] (30,61) rectangle (31,62);
\fill[black] (31,61) rectangle (32,62);
\fill[black] (59,61) rectangle (60,62);
\fill[black] (60,61) rectangle (61,62);
\fill[black] (61,61) rectangle (62,62);
\fill[black] (31,62) rectangle (32,63);
\fill[black] (62,62) rectangle (63,63);
\fill[black] (22,63) rectangle (23,64);
\fill[black] (30,63) rectangle (31,64);
\fill[black] (32,63) rectangle (33,64);
\fill[black] (33,63) rectangle (34,64);
\fill[black] (34,63) rectangle (35,64);
\fill[black] (63,63) rectangle (64,64);
\fill[black] (22,64) rectangle (23,65);
\fill[black] (30,64) rectangle (31,65);
\fill[black] (35,64) rectangle (36,65);
\fill[black] (64,64) rectangle (65,65);
\fill[black] (32,65) rectangle (33,66);
\fill[black] (33,65) rectangle (34,66);
\fill[black] (65,65) rectangle (66,66);
\fill[black] (66,65) rectangle (67,66);
\fill[black] (22,66) rectangle (23,67);
\fill[black] (32,66) rectangle (33,67);
\fill[black] (33,66) rectangle (34,67);
\fill[black] (34,66) rectangle (35,67);
\fill[black] (66,66) rectangle (67,67);
\fill[black] (22,67) rectangle (23,68);
\fill[black] (29,67) rectangle (30,68);
\fill[black] (30,67) rectangle (31,68);
\fill[black] (67,67) rectangle (68,68);
\fill[black] (22,68) rectangle (23,69);
\fill[black] (35,68) rectangle (36,69);
\fill[black] (68,68) rectangle (69,69);
\fill[black] (32,69) rectangle (33,70);
\fill[black] (33,69) rectangle (34,70);
\fill[black] (69,69) rectangle (70,70);
\fill[black] (70,69) rectangle (71,70);
\fill[black] (71,69) rectangle (72,70);
\fill[black] (22,70) rectangle (23,71);
\fill[black] (30,70) rectangle (31,71);
\fill[black] (32,70) rectangle (33,71);
\fill[black] (33,70) rectangle (34,71);
\fill[black] (34,70) rectangle (35,71);
\fill[black] (70,70) rectangle (71,71);
\fill[black] (22,71) rectangle (23,72);
\fill[black] (30,71) rectangle (31,72);
\fill[black] (32,71) rectangle (33,72);
\fill[black] (33,71) rectangle (34,72);
\fill[black] (34,71) rectangle (35,72);
\fill[black] (70,71) rectangle (71,72);
\fill[black] (71,71) rectangle (72,72);
\fill[black] (18,72) rectangle (19,73);
\fill[black] (19,72) rectangle (20,73);
\fill[black] (23,72) rectangle (24,73);
\fill[black] (24,72) rectangle (25,73);
\fill[black] (25,72) rectangle (26,73);
\fill[black] (26,72) rectangle (27,73);
\fill[black] (37,72) rectangle (38,73);
\fill[black] (38,72) rectangle (39,73);
\fill[black] (39,72) rectangle (40,73);
\fill[black] (40,72) rectangle (41,73);
\fill[black] (72,72) rectangle (73,73);
\fill[black] (18,73) rectangle (19,74);
\fill[black] (19,73) rectangle (20,74);
\fill[black] (23,73) rectangle (24,74);
\fill[black] (24,73) rectangle (25,74);
\fill[black] (25,73) rectangle (26,74);
\fill[black] (41,73) rectangle (42,74);
\fill[black] (73,73) rectangle (74,74);
\fill[black] (18,74) rectangle (19,75);
\fill[black] (19,74) rectangle (20,75);
\fill[black] (23,74) rectangle (24,75);
\fill[black] (24,74) rectangle (25,75);
\fill[black] (25,74) rectangle (26,75);
\fill[black] (26,74) rectangle (27,75);
\fill[black] (39,74) rectangle (40,75);
\fill[black] (40,74) rectangle (41,75);
\fill[black] (48,74) rectangle (49,75);
\fill[black] (49,74) rectangle (50,75);
\fill[black] (50,74) rectangle (51,75);
\fill[black] (74,74) rectangle (75,75);
\fill[black] (18,75) rectangle (19,76);
\fill[black] (19,75) rectangle (20,76);
\fill[black] (26,75) rectangle (27,76);
\fill[black] (48,75) rectangle (49,76);
\fill[black] (49,75) rectangle (50,76);
\fill[black] (75,75) rectangle (76,76);
\fill[black] (22,76) rectangle (23,77);
\fill[black] (29,76) rectangle (30,77);
\fill[black] (30,76) rectangle (31,77);
\fill[black] (31,76) rectangle (32,77);
\fill[black] (58,76) rectangle (59,77);
\fill[black] (59,76) rectangle (60,77);
\fill[black] (60,76) rectangle (61,77);
\fill[black] (61,76) rectangle (62,77);
\fill[black] (62,76) rectangle (63,77);
\fill[black] (76,76) rectangle (77,77);
\fill[black] (22,77) rectangle (23,78);
\fill[black] (30,77) rectangle (31,78);
\fill[black] (32,77) rectangle (33,78);
\fill[black] (33,77) rectangle (34,78);
\fill[black] (34,77) rectangle (35,78);
\fill[black] (59,77) rectangle (60,78);
\fill[black] (60,77) rectangle (61,78);
\fill[black] (63,77) rectangle (64,78);
\fill[black] (77,77) rectangle (78,78);
\fill[black] (22,78) rectangle (23,79);
\fill[black] (29,78) rectangle (30,79);
\fill[black] (30,78) rectangle (31,79);
\fill[black] (58,78) rectangle (59,79);
\fill[black] (64,78) rectangle (65,79);
\fill[black] (67,78) rectangle (68,79);
\fill[black] (78,78) rectangle (79,79);
\fill[black] (18,79) rectangle (19,80);
\fill[black] (19,79) rectangle (20,80);
\fill[black] (23,79) rectangle (24,80);
\fill[black] (24,79) rectangle (25,80);
\fill[black] (25,79) rectangle (26,80);
\fill[black] (26,79) rectangle (27,80);
\fill[black] (37,79) rectangle (38,80);
\fill[black] (39,79) rectangle (40,80);
\fill[black] (40,79) rectangle (41,80);
\fill[black] (72,79) rectangle (73,80);
\fill[black] (79,79) rectangle (80,80);
\fill[black] (18,80) rectangle (19,81);
\fill[black] (19,80) rectangle (20,81);
\fill[black] (43,80) rectangle (44,81);
\fill[black] (80,80) rectangle (81,81);
\fill[black] (18,81) rectangle (19,82);
\fill[black] (19,81) rectangle (20,82);
\fill[black] (23,81) rectangle (24,82);
\fill[black] (24,81) rectangle (25,82);
\fill[black] (25,81) rectangle (26,82);
\fill[black] (44,81) rectangle (45,82);
\fill[black] (45,81) rectangle (46,82);
\fill[black] (46,81) rectangle (47,82);
\fill[black] (81,81) rectangle (82,82);
\fill[black] (18,82) rectangle (19,83);
\fill[black] (19,82) rectangle (20,83);
\fill[black] (47,82) rectangle (48,83);
\fill[black] (82,82) rectangle (83,83);
\fill[black] (18,83) rectangle (19,84);
\fill[black] (19,83) rectangle (20,84);
\fill[black] (23,83) rectangle (24,84);
\fill[black] (24,83) rectangle (25,84);
\fill[black] (25,83) rectangle (26,84);
\fill[black] (26,83) rectangle (27,84);
\fill[black] (39,83) rectangle (40,84);
\fill[black] (40,83) rectangle (41,84);
\fill[black] (41,83) rectangle (42,84);
\fill[black] (48,83) rectangle (49,84);
\fill[black] (49,83) rectangle (50,84);
\fill[black] (74,83) rectangle (75,84);
\fill[black] (83,83) rectangle (84,84);
\fill[black] (20,84) rectangle (21,85);
\fill[black] (27,84) rectangle (28,85);
\fill[black] (28,84) rectangle (29,85);
\fill[black] (51,84) rectangle (52,85);
\fill[black] (52,84) rectangle (53,85);
\fill[black] (53,84) rectangle (54,85);
\fill[black] (54,84) rectangle (55,85);
\fill[black] (56,84) rectangle (57,85);
\fill[black] (57,84) rectangle (58,85);
\fill[black] (84,84) rectangle (85,85);
\fill[black] (22,85) rectangle (23,86);
\fill[black] (30,85) rectangle (31,86);
\fill[black] (32,85) rectangle (33,86);
\fill[black] (33,85) rectangle (34,86);
\fill[black] (34,85) rectangle (35,86);
\fill[black] (35,85) rectangle (36,86);
\fill[black] (63,85) rectangle (64,86);
\fill[black] (64,85) rectangle (65,86);
\fill[black] (66,85) rectangle (67,86);
\fill[black] (85,85) rectangle (86,86);
\fill[black] (22,86) rectangle (23,87);
\fill[black] (30,86) rectangle (31,87);
\fill[black] (32,86) rectangle (33,87);
\fill[black] (33,86) rectangle (34,87);
\fill[black] (34,86) rectangle (35,87);
\fill[black] (35,86) rectangle (36,87);
\fill[black] (68,86) rectangle (69,87);
\fill[black] (70,86) rectangle (71,87);
\fill[black] (71,86) rectangle (72,87);
\fill[black] (86,86) rectangle (87,87);
\fill[black] (22,87) rectangle (23,88);
\fill[black] (29,87) rectangle (30,88);
\fill[black] (30,87) rectangle (31,88);
\fill[black] (31,87) rectangle (32,88);
\fill[black] (35,87) rectangle (36,88);
\fill[black] (58,87) rectangle (59,88);
\fill[black] (59,87) rectangle (60,88);
\fill[black] (60,87) rectangle (61,88);
\fill[black] (64,87) rectangle (65,88);
\fill[black] (67,87) rectangle (68,88);
\fill[black] (76,87) rectangle (77,88);
\fill[black] (87,87) rectangle (88,88);
\draw[black, thin] (0,0) rectangle (88,88);
\foreach \t in {1,18,40,60,88} {
\draw[thin] (\t - 0.5, 0) -- (\t - 0.5, -1.2) node[above, font=\scriptsize] {$\t$};
\draw[thin] (0, \t - 0.5) -- (-1.2, \t - 0.5) node[left, font=\scriptsize] {$\t$};
}
\draw[decorate, decoration={brace, amplitude=3pt}, thin] (90.2,0.3) -- (90.2,17.7) node[midway, right=4pt, font=\scriptsize] {virtual};
\draw[decorate, decoration={brace, amplitude=5pt}, thin] (90.2,18.3) -- (90.2,87.7) node[midway, right=6pt, font=\scriptsize] {real};
\end{tikzpicture}
\caption{\small Non-zero entries of the $\ep$-factorised connection $\connection$ of Eq.~\eqref{eq:connection}, summed over all kernels, for the eighty-eight two-loop master integrals, with the diagonal blocks of the virtual system (rows $1$ to $18$) and of the real system (rows $19$ to $88$) shaded.}
\label{fig:sparsity}
\end{figure}

The connection of the $\ep$-factorised systems is
\begin{equation}
\label{eq:connection}
\connection = \sum_{i} \connection_i\, \dd{\kernelForm_i} \comma
\end{equation}
with constant rational matrices $\connection_i$ and forty-one kernels $\dd{\kernelForm_i}$, of which thirty-two are logarithmic and nine elliptic; they are listed in App.~\ref{app:kernels}.
For the two-loop systems, the non-zero entries of the connections are shown in Fig.~\ref{fig:sparsity}.

The master integrals $\vec{\masterCanonical}$ are normalised such that their expansions start at $\order{\ep^0}$, and each of them is constructed through the order in $\ep$ that the amplitude requires.
Consequently, the solution of Eq.~\eqref{eq:canonical} is a series in $\ep$ whose coefficients are Chen iterated integrals~\cite{Chen:1977oja},
\begin{align}
\label{eq:chenSolution}
\strutFour \vec{\masterCanonical}(\bjorkenInv, \XOne) &= \sum_{n \geq 0} \ep^n \sum_{k = 0}^{n} \sum_{i_1, \dots, i_k} \connection_{i_1} \cdots \connection_{i_k}\, \chen_{i_1 \dots i_k}\, \vec{\masterCanonical}^{(n - k)}(1, 0) \comma\\
\strutFour \chen_{i_1 \dots i_k} &= \int_\gamma \dd{\kernelForm_{i_1}} \cdots \dd{\kernelForm_{i_k}} \comma
\end{align}
where the first kernel is integrated last and the boundary constants in Eq.~\eqref{eq:chenSolution} are the coefficients of $\ep^n$ of the master integrals at the base point $(\bjorkenInv, \XOne) = (1, 0)$.
From this point, the path $\gamma$ runs along the threshold of the respective final state,
\begin{equation}
\label{eq:thresholdLine}
\bjorkenInv = 1 + n_\mathrm{Q}^2\, \XOne \comma
\end{equation}
up to the required value of $\XOne$, and then continues at fixed $\XOne$ to the required value of $\bjorkenInv$.
At the corner, the kernels have logarithmic singularities, which are regularised with a tangential base point.
In the local expansion along the path, this amounts to integrating every power of a logarithm term by term without an integration constant.
By the integrability condition of Eq.~\eqref{eq:integrability}, the iterated integrals depend only on the homotopy class of $\gamma$.

Iterated integrals over logarithmic kernels alone reduce to multiple polylogarithms~\cite{Goncharov:1998kja} wherever the roots can be rationalised, whilst those that contain an elliptic kernel do not.
At two loops, the coefficient functions are of transcendental weight at most three, and at most four in the coefficient of $\FDelta{y}$, with the threshold variable $y$ of Eq.~\eqref{eq:thresholdVariable}.
\subsection{Elliptic Sector}
\label{subsec:ellipticSector}
We now turn to the elliptic sector.
The equal-mass sunrise forms a single diagonal block of size two in the two-loop real system.
On the maximal cut, it depends on $\bjorkenInv$ and $\XOne$ only through
\begin{equation}
\label{eq:sunriseVariable}
\sunriseVariable = \frac{\XOne}{\bjorkenInv - 1} = \frac{\mSquared}{(\hat{p} + q)^2} \comma
\end{equation}
which reduces the problem to one variable and leads to the second-order Picard-Fuchs operator
\begin{equation}
\label{eq:methodPicardFuchs}
\picardFuchs = \dv[2]{\sunriseVariable} - \left( \frac{1}{1 - \sunriseVariable} - \frac{1}{\sunriseVariable} + \frac{9}{1 - 9\sunriseVariable} \right) \dv{\sunriseVariable} - \left( \frac{3}{\sunriseVariable} + \frac{3}{4(1 - \sunriseVariable)} + \frac{81}{4(1 - 9\sunriseVariable)} \right) \stop
\end{equation}
As shown in App.~\ref{app:ellipticMoments}, it is equivalent to the Picard-Fuchs operator of the equal-mass sunrise integral, Eq.~\eqref{eq:bananaPicardFuchs}.
Its regular singular points are $0$, $\tfrac{1}{9}$, $1$ and $\infty$, where $\sunriseVariable = \tfrac{1}{9}$ is the three-particle threshold.
We take $\period_0$ as the solution of $\picardFuchs\, \period_0 = 0$ that is holomorphic at this threshold and normalised to $\period_0(\tfrac{1}{9}) = 1$.
The period of the two-variable system then reads
\begin{equation}
\label{eq:systemPeriod}
\period(\bjorkenInv, \XOne) = \frac{\period_0(\sunriseVariable)}{\bjorkenInv - 1} \comma
\end{equation}
which satisfies
\begin{equation}
\label{eq:systemPeriodScaling}
\XOne\, \partial_\XOne \period + (\bjorkenInv - 1)\, \partial_\bjorkenInv \period + \period = 0 \stop
\end{equation}

The $\ep$-factorised form requires one additional transcendental function $\transcendental$, which we define through its total differential, with the root $\squareRoot_3$ of Eq.~\eqref{eq:rootsLast},
\begin{align}
\label{eq:methodTranscendental}
\strutThree \dd{\transcendental} &= \frac{1}{3\squareRoot_3} \bigg\{ -(1 + \XOne) \Big[ (1 + \bjorkenInv)\, \period + \left( \bjorkenInv^2 + 3\bjorkenInv - 1 - 9\XOne \right) \partial_\bjorkenInv \period \Big] \dd{\bjorkenInv} \nonumber\\*
\strutThree &\phantom{{}={}} + \frac{\bjorkenInv}{\XOne} \Big[ (1 - 4\XOne + 2\bjorkenInv + \XOne\bjorkenInv)\, \period
+ \left( \XOne\bjorkenInv^2 + 2\bjorkenInv^2 - 8\XOne\bjorkenInv - \bjorkenInv + 7\XOne - 1 \right) \partial_\bjorkenInv \period \Big] \dd{\XOne} \bigg\} \comma
\end{align}
with the boundary value at threshold
\begin{equation}
\label{eq:transcendentalBoundary}
\transcendental(1 + 9\XOne, \XOne) = \frac{5}{9} - \frac{\sqrt{(1 + \XOne)(1 + 9\XOne)}}{9\XOne} \stop
\end{equation}
Since only $\period$, $\partial_\bjorkenInv \period$ and $\squareRoot_3$ enter Eq.~\eqref{eq:methodTranscendental}, $\transcendental$ is a single iterated integral over the period, and its constant $5/9$ is a convention.
An equivalent function $\transcendental_\mathrm{CGL}$ was introduced in~\cite{Caola:2026kvl}, to which ours is related by
\begin{equation}
\label{eq:methodTranscendentalRelation}
\transcendental = 2\, \transcendental_\mathrm{CGL} - \frac{\bjorkenInv\, (1 + 2\bjorkenInv - 7\XOne + \XOne\bjorkenInv)}{3\squareRoot_3}\, \period + \frac{5}{9} \comma
\end{equation}
with the same normalisation of $\period_0$ at threshold.
In terms of $\period$, $\partial_\bjorkenInv \period$, $\transcendental$ and the roots of Eqs.~\eqref{eq:roots}--\eqref{eq:rootsLast}, the couplings of the elliptic sector to all its supersectors are $\ep$-factorised as well, and no further transcendental functions arise.
\subsection{Boundary Conditions}
\label{subsec:boundaryConditions}
To complete the solution, each master integral has to be fixed at one point.
We choose the threshold of its final state, Eq.~\eqref{eq:thresholdLine}, where the phase space closes, and use the variable
\begin{equation}
\label{eq:thresholdVariable}
y = 1 - \frac{1 + n_\mathrm{Q}^2\, \XOne}{\bjorkenInv} \comma
\end{equation}
which vanishes on that line.
There, the integrals of the real shell contain powers $y^{-1 + a\ep}$ with non-zero integer $a$, and those of the virtual shell sit at $y = 0$ for $n_\mathrm{Q} = 1$.
In the coefficient functions, these powers are expanded in distributions,
\begin{equation}
\label{eq:plusDistributions}
y^{-1 + a\ep} = \frac{\FDelta{y}}{a\ep} + \sum_{k \geq 0} \frac{(a\ep)^k}{k!} \left[ \frac{\log^k y}{y} \right]_+ \comma
\end{equation}
where the plus distributions are defined by
\begin{equation}
\label{eq:plusDefinition}
\int_0^1 \dd{y}\, \big[ f(y) \big]_+\, g(y) = \int_0^1 \dd{y}\, f(y)\, \big[ g(y) - g(0) \big] \stop
\end{equation}
No such powers arise for the final state with three heavy quarks.
Its contributions are therefore regular functions on the support of Eq.~\eqref{eq:partonicThresholdZ}, and the distributions are confined to the final states with one heavy quark.

The boundary constants of Eq.~\eqref{eq:chenSolution} are the regularised values of the master integrals $\vec{\masterCanonical}$ at the base point $y = \XOne = 0$, that is, $(\bjorkenInv, \XOne) = (1, 0)$, with the limit in $y$ taken first.
In the first setup, we evaluate the master integrals with \textsc{AMFlow}~\cite{Liu:2022chg} to $150$ digits at the point
\begin{equation}
\label{eq:fitPoint}
(y, \XOne) = \big( 10^{-3}, 10^{-2} \big)
\end{equation}
close to each threshold and solve for the constants order by order in $\ep$.
By means of the integer-relation algorithm PSLQ~\cite{bailey1991polynomial}, each of them is recognised as a rational linear combination of products of
\begin{equation}
\label{eq:boundaryBasis}
\pi \comma \quad \mzv{2n + 1} \comma \quad \log 2 \comma \quad \mathrm{Li}_4\big(\tfrac{1}{2}\big) \comma \quad \mathrm{Li}_5\big(\tfrac{1}{2}\big) \comma \quad \log 3 \comma \quad \sqrt{3} \comma \quad i \stop
\end{equation}
The constant $\log 2$ and the two polylogarithms occur only in the virtual shell, $\log 3$ and $\sqrt{3}$ only for the three-heavy-quark final state, whose sunrise sector introduces them, and the imaginary unit only for the final states with one heavy quark.
Most of them drop out of the coefficient functions, where only products of $\mzv{2}$, $\mzv{3}$, $\mzv{4}$ and $\log 2$ up to weight four remain, together with $\sqrt{3}\, \pi$ in the three-heavy-quark final state.

In the second setup, the boundary constants are fixed directly at the threshold of each final state.
There the solutions of the differential equations behave as powers $y^{-a\ep}$, with $a = 2$, $3$ and $4$ for the hard, collinear and soft regions of the real-virtual integrals and $a = 4$ for the double-real ones, so that the constants follow from the leading threshold behaviour of a few master integrals.
The regions are identified with \textsc{asy}~\cite{Pak:2010pt,Jantzen:2012mw}.
For the double-real final states, the leading terms are two- and three-particle phase-space integrals, which are known in closed form at threshold, where three heavy quarks are non-relativistic.
For the real--virtual and virtual integrals, Feynman parametrisation yields them in terms of $\Gamma$ functions and of the hypergeometric functions ${}_2F_1$ and ${}_3F_2$, which we expand in $\ep$ with \textsc{HypExp}~\cite{Huber:2005yg,Huber:2007dx}.
The master integrals have been checked numerically with \textsc{pySecDec}~\cite{Borowka:2017idc}.

As a final check, all master integrals agree with \textsc{AMFlow} at further points, close to and far from threshold, to at least twenty digits at every order in $\ep$ that enters the coefficient functions.
\subsection{Renormalisation and Mass Factorisation}
\label{subsec:methodRenormalisation}
With the master integrals at hand, the bare partonic structure functions are renormalised and mass-factorised directly in $z$-space.
The coupling is renormalised in the $\overline{\mathrm{MS}}$ scheme~\cite{tHooft:1973mfk,Bardeen:1978yd} with $\flvNL + \flvNH$ active flavours.
Since CC DIS is an electroweak process at LO, one-loop renormalisation of the strong coupling is sufficient for the NNLO calculation,
\begin{equation}
\label{eq:couplingConstant}
Z_a = 1 - \frac{\aStrongRen}{\ep}\, \betaFunction{0}(\flvNL + \flvNH) + \order{\aStrongRen^2} \comma \qquad \betaFunction{0}(n) = \frac{11}{3}\, \colCA - \frac{4}{3}\, \colTF\, n \comma
\end{equation}
with $\aStrongRen = \alphaStrongRen(\muSquared)/(4\pi)$ at the renormalisation scale $\mu = \mu_R$ and $\betaFunction{0}(n)$ the leading coefficient of the $\beta$-function for $n$ active flavours.
Subsequently, the heavy quark is decoupled from the running of the coupling~\cite{Collins:1978wz,Chetyrkin:1997un},
\begin{equation}
\label{eq:decoupling}
\aStrongRen^{(\flvNL + \flvNH)}(\mu_R^2) = \aStrongRen^{(\flvNL)}(\mu_R^2) \left[ 1 + \frac{4}{3}\, \colTF\, \flvNH\, \aStrongRen^{(\flvNL)}(\mu_R^2) \log\frac{\mu_R^2}{\mSquared} \right] + \order{\aStrongRen^3} \comma
\end{equation}
which we use in $\dim$ dimensions, with its terms of $\order{\ep}$ and $\order{\ep^2}$.
Like the parton distributions, the coefficient functions thus refer to the $\flvNL$ light flavours.
Results in the coupling of $\flvNL + \flvNH$ flavours, as in~\cite{Caola:2026kvl}, follow by inserting the inverse of Eq.~\eqref{eq:decoupling}.

\paragraph{Field renormalisation.}
The quark and gluon fields are renormalised on shell~\cite{Broadhurst:1991fy,Bierenbaum:2009mv,Chen:2025iul}.
In dimensional regularisation, the constants $Z_3$ of the gluon and $Z_{2,\light}$ of a light quark receive contributions only from heavy-quark loops, whilst $Z_{2,\heavy}$ is the constant of the heavy quark,
\begin{align}
\label{eq:masslessConstants}
\strutThree Z_3 &= 1 - \frac{4}{3}\, \aStrongRen\, \colTF \flvNH \left( \frac{\muSquared}{\mSquared} \right)^{\ep} \left[ \frac{1}{\ep} + \frac{1}{2}\, \mzv{2}\, \ep - \frac{1}{3}\, \mzv{3}\, \ep^2 \right] + \order{\aStrongRen^2, \ep^3} \comma\\
\strutThree Z_{2,\light} &= 1 + \aStrongRen^2\, \colCF \colTF \flvNH \left( \frac{\muSquared}{\mSquared} \right)^{2\ep} \left[ \frac{1}{\ep} - \frac{5}{6} + \left( \frac{89}{36} + \mzv{2} \right) \ep \right] + \order{\aStrongRen^3, \ep^2} \comma\\
\label{eq:massConstant}
\strutThree Z_{2,\heavy} &= 1 - \aStrongRen\, \colCF \left( \frac{\muSquared}{\mSquared} \right)^{\ep} \left[ \frac{3}{\ep} + 4 + \left( 8 + \frac{3}{2}\, \mzv{2} \right) \ep + \left( 16 + 2\, \mzv{2} - \mzv{3} \right) \ep^2 \right] + \order{\aStrongRen^2, \ep^3} \stop
\end{align}
The ghost constant starts at $\order{\aStrongRen^2}$ and multiplies amplitudes of $\order{\aStrongRen^2}$, so that external ghosts require no $Z$-factor at this order.
Nor do the external currents, at first order in the electroweak coupling.
For the virtual corrections with the heavy quark as the only final-state particle, $Z_{2,\heavy}$ is required to $\order{\aStrongRen^2}$~\cite{Broadhurst:1991fy}.
Every final-state parton and, once, the incoming parton contribute renormalisation constant, which accounts for the cuts through self-energy insertions discarded in Sec.~\ref{subsec:unitarityCuts}.

\paragraph{Mass renormalisation.}
The heavy-quark mass is renormalised in the on-shell scheme~\cite{Gray:1990yh} using the method of counterterms, with
\begin{equation}
\label{eq:massCounterterm}
Z_m = Z_{2,\heavy} + \order{\aStrongRen^2} \comma
\end{equation}
where the counterterm diagrams are obtained by inserting the mass counterterm into an uncut heavy-quark propagator.

The results obtained with the on-shell mass $m$ can be converted to the $\overline{\mathrm{MS}}$ scheme by a finite renormalisation of the heavy-quark mass. The two mass definitions are related perturbatively by
\begin{equation}
m = m(\mu)\left[1 + \aStrongRen\,\delta m^{(1)}(\mu) + \aStrongRen^2\,\delta m^{(2)}(\mu) + \order{\aStrongRen^3}\right] \comma
\end{equation}
where $m(\mu)$ denotes the running $\overline{\mathrm{MS}}$ mass and
$\delta m^{(1)}$ and $\delta m^{(2)}$ are the one- and two-loop conversion coefficient~\cite{Gray:1990yh,Herren:2017osy}.
Substituting this relation into the structure functions \eqref{eq:collinearFactorisation} and consistently re-expanding in $\aStrongRen$ yields the corresponding results in the $\overline{\mathrm{MS}}$ scheme, see~\cite{Alekhin:2010sv,xFitterDevelopersTeam:2016myj}.

\paragraph{Axial-vector current.}
In the Larin scheme of Sec.~\ref{subsec:hadronicTensor}, the QCD corrections to the non-singlet axial-vector current are renormalised by $Z_A$ and restored to the form of an anticommuting $\gammaFive$ by the finite constant $Z_5$~\cite{Larin:1991tj},
\begin{align}
\label{eq:axialConstant}
\strutThree Z_A &= 1 + \frac{\aStrongRen^2}{\ep}\, \colCF \left( \frac{22}{3}\, \colCA - \frac{8}{3}\, \colTF (\flvNL + \flvNH) \right) + \order{\aStrongRen^3} \comma\\
\label{eq:finiteConstant}
\strutThree Z_5 &= 1 - 4\, \aStrongRen\, \colCF + \aStrongRen^2\, \colCF \left( 22\, \colCF - \frac{107}{9}\, \colCA + \frac{4}{9}\, \colTF (\flvNL + \flvNH) \right) + \order{\aStrongRen^3} \stop
\end{align}
The AA amplitude is multiplied by $(Z_A Z_5)^2$, and the AV and VA amplitudes by $Z_A Z_5$.
Since the axial-vector currents of the charged current never close on a quark loop by themselves, the constants of the flavour-singlet axial-vector current do not contribute.

\paragraph{Mass factorisation.}
At this stage, the renormalised partonic coefficient functions $\hat{C}_{i,k}$ still contain collinear singularities from the massless initial-state partons, which are removed by
\begin{equation}
\label{eq:xMassFactorisation}
\hat{C}_{i,k} = \sum_{j} C_{i,j} \otimes \Gamma_{jk} \comma \qquad (f \otimes g)(z) = \int_0^1 \dd{z_1} \int_0^1 \dd{z_2}\, \FDelta{z - z_1 z_2}\, f(z_1)\, g(z_2) \comma
\end{equation}
with the transition functions
\begin{align}
\label{eq:transitionFunctions}
\strutThree \Gamma_{jk} &= \delta_{jk}\, \FDelta{1 - z} - \frac{\aStrongRen}{\ep}\, P^{(0)}_{jk} \nonumber\\*
\strutThree &\phantom{{}={}} + \aStrongRen^2 \bigg[ \frac{1}{2\ep^2} \Big( \sum_{l} P^{(0)}_{jl} \otimes P^{(0)}_{lk} + \betaFunction{0}(\flvNL)\, P^{(0)}_{jk} \Big) - \frac{1}{2\ep}\, P^{(1)}_{jk} \bigg] + \order{\aStrongRen^3} \comma
\end{align}
where $P_{jk}$ are the splitting functions of $\flvNL$ flavours~\cite{Altarelli:1977zs,Curci:1980uw,Furmanski:1980cm}.
Inverting Eq.~\eqref{eq:xMassFactorisation} order by order gives
\begin{align}
\label{eq:xCounterterms}
\strutThree C^{(1)}_{i,k} &= \hat{C}^{(1)}_{i,k} + \frac{1}{\ep} \sum_{j} \hat{C}^{(0)}_{i,j} \otimes P^{(0)}_{jk} \comma\\
\strutThree C^{(2)}_{i,k} &= \hat{C}^{(2)}_{i,k} + \frac{1}{\ep} \sum_{j} \hat{C}^{(1)}_{i,j} \otimes P^{(0)}_{jk} \nonumber\\*
\strutThree &\phantom{{}={}} + \sum_{j} \hat{C}^{(0)}_{i,j} \otimes \bigg[ \frac{1}{2\ep^2} \Big( \sum_{l} P^{(0)}_{jl} \otimes P^{(0)}_{lk} - \betaFunction{0}(\flvNL)\, P^{(0)}_{jk} \Big) + \frac{1}{2\ep}\, P^{(1)}_{jk} \bigg] \comma
\end{align}
where the one-loop functions are required up to $\order{\ep}$ and the Born functions up to $\order{\ep^2}$.
An initial-state collinear singularity requires a massless parton in the final state, so that the counterterms act only on the final states with one heavy quark.
We evaluate the convolutions analytically.
The regular part of a splitting function, integrated against an iterated integral, yields iterated integrals over the kernels of App.~\ref{app:kernels}, whilst $\FDelta{1 - z}$ and $[1/(1 - z)]_+$ map onto $\FDelta{y}$ and the plus distributions in $y$.
Before the convolution, the partonic functions are brought to the normalisation of Eq.~\eqref{eq:collinearFactorisation}, and $F_L$ is formed only afterwards.

All coefficient functions are given at $\mu_R^2 = \mu_F^2 = \QSquared$.
For other scales, their dependence follows from the scale independence of the structure functions, together with the evolution of the parton distributions and of the coupling,
\begin{align}
\label{eq:scaleDependence}
\strutThree C^{(1)}_{i,k} &\to C^{(1)}_{i,k} - \namedLogarithm{F} \sum_{j} C^{(0)}_{i,j} \otimes P^{(0)}_{jk} \comma\\
\strutThree C^{(2)}_{i,k} &\to C^{(2)}_{i,k} + \betaFunction{0}(\flvNL)\, \namedLogarithm{R}\, C^{(1)}_{i,k} - \namedLogarithm{F} \sum_{j} \Big( C^{(1)}_{i,j} \otimes P^{(0)}_{jk} + C^{(0)}_{i,j} \otimes P^{(1)}_{jk} \Big) \nonumber\\*
\strutThree &\phantom{{}={}} + \sum_{j} C^{(0)}_{i,j} \otimes \bigg[ \frac{\namedLogarithm{F}^2}{2} \sum_{l} P^{(0)}_{jl} \otimes P^{(0)}_{lk} + \betaFunction{0}(\flvNL) \Big( \frac{\namedLogarithm{F}^2}{2} - \namedLogarithm{R}\, \namedLogarithm{F} \Big) P^{(0)}_{jk} \bigg] \comma
\end{align}
with $\namedLogarithm{R} = \log(\mu_R^2/\QSquared)$ and $\namedLogarithm{F} = \log(\mu_F^2/\QSquared)$.

Three checks conclude the computation.
First, all poles in $\ep$ cancel analytically between the bare amplitude, the renormalisation constants and the mass-factorisation counterterms, for every structure function, current combination and channel, which also tests the master integrals, their boundary constants and the threshold distributions.
Second, the two-loop amplitudes, computed in a general covariant gauge instead of Feynman gauge, are independent of the gauge parameter, as we have verified analytically through its third power.
Third, the AA and VV results agree exactly.

\section{Mellin Moments}
\label{sec:mellinMoments}
\subsection{Operator Product Expansion}
\label{subsec:operatorProductExpansion}
The Mellin moments of the coefficient functions offer an independent test of the previous section, since they can be computed from the operator product expansion (OPE) without any phase-space integration.
We follow the method of~\cite{Klann:2026svr,Klann:2026zuu}.
In the deep-inelastic limit, the hadronic tensor of Eq.~\eqref{eq:hadronicTensor} is dominated by light-like separations~\cite{Muta:2010xua}.
As these need not be small, a local OPE cannot be applied to the hadronic tensor directly.
One therefore considers the time-ordered forward amplitude of the two currents,
\begin{equation}
\label{eq:forwardAmplitude}
T_{\mu\nu}(p,q) = i \int \dd[4]{z}\, e^{i \dotProduct{q}{z}} \bra{\hadron} \mathcal{T} \big\{ J^\dagger_\mu(z)\, J_\nu(0) \big\} \ket{\hadron} \comma
\end{equation}
which admits a local OPE in the unphysical region $|\bjorken| > 1$.
The hadronic tensor is recovered as its discontinuity across the physical cut,
\begin{equation}
\label{eq:opticalTheorem}
W_{\mu\nu}(p,q) = \frac{1}{2\pi} \Im T_{\mu\nu}(p,q) \stop
\end{equation}

At leading twist, the OPE involves the twist-two quark ($\psi$) and gluon field strength ($G^{\mu\nu}$) operators of spin $N$,
\begin{align}
\label{eq:operators}
\strutTwo \operator_{a}^{\mu_1 \dots \mu_N} &= \symmetric\, \bar{\psi}_{\light}\, \lambda^a_{\light}\, \gamma^{\mu_1} D^{\mu_2} \cdots D^{\mu_N} \psi_{\light} \comma\\
\strutTwo \operator_{\partonQuark}^{\mu_1 \dots \mu_N} &= \symmetric\, \bar{\psi}_{\light}\, \gamma^{\mu_1} D^{\mu_2} \cdots D^{\mu_N} \psi_{\light} \comma\\
\label{eq:operatorsGluon}
\strutTwo \operator_{\partonGluon}^{\mu_1 \dots \mu_N} &= \symmetric\, G^{\lambda \mu_1} D^{\mu_2} \cdots D^{\mu_{N - 1}} G^{\mu_N}{}_{\lambda} \comma
\end{align}
where $\symmetric$ denotes symmetrisation in $\mu_1, \dots, \mu_N$ and subtraction of traces, and $\lambda^a_{\light}$ are the generators of the light-flavour group.
Since only light quarks enter the operators, the heavy quark contributes only through the coefficient functions.
If hadron-mass effects are neglected, the operator matrix elements are
\begin{equation}
\label{eq:operatorMatrixElements}
\bra{\hadron} \operator_k^{\lambda_1 \dots \lambda_N} \ket{\hadron} = \symmetric\, p^{\lambda_1} \cdots p^{\lambda_N}\, \ome{k}{\hadron} \comma
\end{equation}
whilst the expansion of the symmetric transverse part of the amplitude reads
\begin{align}
\label{eq:ope}
\strutThree T^{\perp}_{\mu\nu} &= 2 \sum_{N} \sum_{k} \left( \frac{2}{\QSquared} \right)^{N} \Big[ e_{\mu\nu\lambda_1\lambda_2}\, C'_{L,k}(N) + d_{\mu\nu\lambda_1\lambda_2}\, C'_{2,k}(N) \Big]
q_{\lambda_3} \cdots q_{\lambda_N} \bra{\hadron} \operator_k^{\lambda_1 \dots \lambda_N} \ket{\hadron} \comma\\
\label{eq:opeTensors}
\strutThree e_{\mu\nu\lambda_1\lambda_2} &= \Big( g_{\mu\nu} - \frac{q_\mu q_\nu}{\qSquared} \Big)\, q_{\lambda_1} q_{\lambda_2} \comma\\
\strutThree d_{\mu\nu\lambda_1\lambda_2} &= g_{\mu\lambda_1}\, q_\nu\, q_{\lambda_2} + g_{\nu\lambda_2}\, q_\mu\, q_{\lambda_1} - g_{\mu\lambda_1}\, g_{\nu\lambda_2}\, \qSquared - g_{\mu\nu}\, q_{\lambda_1} q_{\lambda_2} \comma
\end{align}
where $k$ runs over the operators of Eqs.~\eqref{eq:operators}-\eqref{eq:operatorsGluon}, and $C'_{L,k}$ and $C'_{2,k}$ are the coefficient functions of the transverse part, specified below.
As the expansion holds at the operator level, the coefficient functions are independent of the external states.
Inserting the matrix elements, we find that the transverse part decomposes as
\begin{align}
\label{eq:amplitudeTransverse}
\strutThree T^{\perp}_{\mu\nu} &= 2 \big[ e_{\mu\nu}\, T_L + d_{\mu\nu}\, T_2 \big] \comma\\
\label{eq:invariants}
\strutThree T_i &= \sum_N \bjorken^{-N} \sum_{k} \ome{k}{\hadron}\, C'_{i,k}(N) \comma \qquad i \in \set{L, 2} \comma
\end{align}
with the tensors of Eqs.~\eqref{eq:transverseTensors}, \eqref{eq:transverseTensorsD}.
Their normalisation differs from that of Eq.~\eqref{eq:amplitudeDecomposition}.
To extract $T_L$ and $T_2$, up to the common factor of two, we use the projectors
\begin{align}
\label{eq:projectors}
\strutThree \mathcal{P}_{\symmetric,L}^{\mu\nu} &= -\frac{\qSquared}{\dotProduct[2]{p}{q}}\, p^\mu p^\nu \comma\\
\label{eq:projectorsTwo}
\strutThree \mathcal{P}_{\symmetric,2}^{\mu\nu} &= -\frac{\dim - 1}{\dim - 2}\, \frac{\qSquared}{\dotProduct[2]{p}{q}}\, p^\mu p^\nu - \frac{1}{\dim - 2}\, g^{\mu\nu} \stop
\end{align}
Since neither the vector nor the axial-vector current is conserved, however, these projectors also receive contributions from the non-transverse structures of Eq.~\eqref{eq:transverseDecomposition}.
For a massless hadron, they extract the combinations
\begin{align}
\label{eq:projectedCombinations}
\strutThree F_L' &= F_L + 4\bjorken^2 F_4' \comma\\
\label{eq:projectedCombinationsTwo}
\strutThree F_2' &= F_2 + \frac{4\dim}{\dim - 2}\, \bjorken^2 F_4' - \frac{2}{\dim - 2}\, \bjorken F_5' \comma
\end{align}
which coincide with $F_L$ and $F_2$ for conserved currents, and whose coefficient functions are in four dimensions
\begin{align}
\label{eq:projectedCoefficients}
\strutTwo C'_{L,k} &= 4\, C_{4,k} \comma\\
\label{eq:projectedCoefficientsTwo}
\strutTwo C'_{2,k} &= 8\, C_{4,k} + 4\, C_{1,k} - C_{5,k} \stop
\end{align}
Finally, analytic continuation, crossing and the optical theorem identify the coefficients of the OPE with the Mellin moments
\begin{equation}
\label{eq:moments}
C'_{i,k}(N) = \int_0^1 \dd{z}\, z^{N - 1}\, C'_{i,k}(z) \comma \qquad i \in \set{L, 2} \comma
\end{equation}
in the normalisation of Eq.~\eqref{eq:collinearFactorisation}, where the integral ends at the threshold of Eq.~\eqref{eq:partonicThresholdZ}.
Crossing exchanges the $W^+$ and $W^-$-bosons, and we consider the average of the two, for which only even $N$ occur.
\subsection{Harmonic Projection}
\label{subsec:harmonicProjection}
To extract a single moment, we employ the method of projectors~\cite{Gorishnii:1983su,Gorishnii:1986gn}.
Its central object is the symmetric and traceless harmonic tensor of rank $N$ built from $q$.
Normalised by $q_{\mu_N} H_N^{\mu_1 \dots \mu_N} = \qSquared\, H_{N - 1}^{\mu_1 \dots \mu_{N - 1}}$~\cite{Larin:1996wd}, it reads
\begin{align}
\label{eq:harmonicTensor}
\strutThree H_N^{\mu_1 \dots \mu_N} &= \sum_{K = 0}^{\lfloor N/2 \rfloor} (\qSquared)^K\, h^N_{2K} \sum_{\sigma} g^{\sigma(\mu_1) \sigma(\mu_2)} \cdots g^{\sigma(\mu_{2K - 1}) \sigma(\mu_{2K})}\, q^{\sigma(\mu_{2K + 1})} \cdots q^{\sigma(\mu_N)} \comma\\
\label{eq:harmonicCoefficient}
\strutThree h^N_{2K} &= (-1)^K\, 2^{N - K}\, \frac{\FGamma{\dim - 2}\, \FGamma{\dim/2 - 1 + N - K}}{\FGamma{\dim - 2 + N}\, \FGamma{\dim/2 - 1}} \comma
\end{align}
where $\sigma$ runs over all inequivalent permutations of the indices.
With this tensor, the harmonic projection
\begin{equation}
\label{eq:harmonicProjector}
\harmonicProjector(\,\cdot\,) = \frac{1}{2^N}\, \frac{H_N^{\mu_1 \dots \mu_N}}{N!}\, \frac{\partial^N}{\partial \hat{p}^{\mu_1} \cdots \partial \hat{p}^{\mu_N}} (\,\cdot\,) \bigg|_{\hat{p} = 0}
\end{equation}
selects the terms with exactly $N$ powers of the partonic momentum and yields
\begin{equation}
\label{eq:projectedInvariants}
T_{i,\parton}(N) \equiv \harmonicProjector\big( T_{i,\parton} \big) = (-1)^N \sum_{k} \ome{k}{\parton}\, C'_{i,k}(N) \comma
\end{equation}
with the operator matrix elements $\ome{k}{\parton}$ of the quark and gluon operators between partonic states.
At the level of the graphs, the projection requires all propagators that carry $\hat{p}$ to be expanded, for instance
\begin{equation}
\label{eq:propagatorExpansion}
\frac{1}{(k + \hat{p})^2 - \mSquared} = \frac{1}{k^2 - \mSquared} \sum_{n = 0}^{\infty} \left( -\frac{2\, \dotProduct{k}{\hat{p}}}{k^2 - \mSquared} \right)^n \comma
\end{equation}
with $\hat{p}^2 = 0$.
Every graph thereby reduces to two-point integrals in $q$ with massless and massive lines, which depend on $\XOne$ alone.
\subsection{Renormalisation and Mass Factorisation}
\label{subsec:renormalisation}
Like the discontinuity, the forward amplitude is renormalised as in Sec.~\ref{subsec:methodRenormalisation}.
The operators are renormalised in the $\overline{\mathrm{MS}}$ scheme, $O_j \to \sum_k Z_{jk}(N)\, O_k$, so that Eq.~\eqref{eq:projectedInvariants} becomes
\begin{equation}
\label{eq:projectedRenormalised}
T_{i,\parton}(N) = (-1)^N \sum_{j,k} C'_{i,j}(N)\, Z_{jk}(N)\, \ome{k}{\parton} \comma
\end{equation}
with the bare operator matrix elements.
These simplify considerably at $\hat{p} = 0$, where their loop corrections with massless lines are scaleless, and those with a heavy-quark loop cancel against the on-shell constant $Z_3$ and the decoupling of Eq.~\eqref{eq:decoupling}.
Only the tree level remains, which in the kinematic scheme~\cite{Celmaster:1979km,Klann:2026svr} reads
\begin{equation}
\label{eq:kinematicScheme}
\ome{k}{\parton} = \kappa_\parton(N)\, \delta_{k\parton} \comma \qquad \kappa_\partonQuark(N) = 1 \comma \qquad \kappa_\partonGluon(N) = \frac{1}{1 - \ep} \stop
\end{equation}
Normalised to $(-1)^N \kappa_\parton(N)$, the invariants therefore factorise as
\begin{equation}
\label{eq:massFactorisation}
T_{i,k}(N) = \sum_{j} C'_{i,j}(N)\, Z_{jk}(N) \comma
\end{equation}
where the constants $Z_{jk}(N)$, given by the anomalous dimensions $\gamma_{jk} = -P_{jk}$ and $\betaFunction{0}(\flvNL)$, coincide with the moments of the transition functions of Eq.~\eqref{eq:xMassFactorisation}, i.e.\
$Z_{jk}(N) = \Gamma_{jk}(N)$,
\begin{equation}
\label{eq:transitionMoments}
\begin{split}
Z_{jk}(N) &= \delta_{jk} - \frac{\aStrongRen}{\ep}\, P^{(0)}_{jk}(N) \\
&\quad + \aStrongRen^2 \bigg[ \frac{1}{2\ep^2} \Big( \sum_{l} P^{(0)}_{jl}(N)\, P^{(0)}_{lk}(N) + \betaFunction{0}(\flvNL)\, P^{(0)}_{jk}(N) \Big)
- \frac{1}{2\ep}\, P^{(1)}_{jk}(N) \bigg] + \order{\aStrongRen^3} \stop
\end{split}
\end{equation}
As expected, Eq.~\eqref{eq:massFactorisation} is the Mellin transform of Eq.~\eqref{eq:xMassFactorisation}.
To solve it, we expand
\begin{equation}
\label{eq:coefficientEpsilon}
C'_{i,k}(N) = \sum_{m, n} \aStrongRen^m\, \ep^n\, c^{(m,n)}_{i,k}(N) \comma
\end{equation}
and find order by order
\begin{align}
\label{eq:tExpansion}
\strutThree T^{(1)}_{i,k}(N) &= c^{(1,0)}_{i,k}(N) + \ep\, c^{(1,1)}_{i,k}(N) - \frac{1}{\ep}\, c^{(0,0)}_{i,\partonQuark}(N)\, P^{(0)}_{\partonQuark k}(N) + \order{\ep^2} \comma\\
\strutThree T^{(2)}_{i,k}(N) &= c^{(2,0)}_{i,k}(N) - \sum_{j} \Big[ \frac{1}{\ep}\, c^{(1,0)}_{i,j}(N) + c^{(1,1)}_{i,j}(N) \Big] P^{(0)}_{jk}(N)
+ c^{(0,0)}_{i,\partonQuark}(N)\, \Gamma^{(2)}_{\partonQuark k}(N) + \order{\ep} \comma
\end{align}
where the superscript of $\Gamma_{jk}$ denotes the coefficient of $\aStrongRen^2$ in Eq.~\eqref{eq:transitionMoments}, and the Born functions of the projected combinations, given in Eqs.~\eqref{eq:momentsTreeProjected}, \eqref{eq:momentsTreeProjectedLongitudinal}, are exact in $\ep$.
Whilst the poles provide a consistency check, the finite parts determine the moments.
The latter require the one-loop amplitudes to $\order{\ep}$.
\subsection{Computation}
\label{subsec:computation}
The treatment of gluon polarisations and external ghosts is that of Sec.~\ref{subsec:amplitudeGeneration}.
In place of Eqs.~\eqref{eq:projectors}, \eqref{eq:projectorsTwo}, we use the $\ep$-independent projectors $g^{\mu\nu}$ and $4 z^2\, \hat{p}^\mu \hat{p}^\nu$, each of which carries a definite power of $z$.
After the harmonic projection, the resulting integrals belong to the integral families~\cite{Klann:2026svr,Klann:2026zuu}
\begin{align}
\label{eq:ccFamilies}
\strutTwo \mathcal{S}_{1;00} &= \set{ k_1^2,\; (k_1 + q)^2 } \comma\\
\strutTwo \mathcal{S}_{1;10} &= \set{ k_1^2 - \mSquared,\; (k_1 + q)^2 } \comma\\
\strutTwo \mathcal{S}_{2;00000} &= \set{ k_1^2,\; (k_1 + q)^2,\; k_2^2,\; (k_2 + q)^2,\; (k_1 - k_2)^2 } \comma\\
\strutTwo \mathcal{S}_{2;01010} &= \set{ k_1^2,\; (k_1 + q)^2 - \mSquared,\; k_2^2,\; (k_2 + q)^2 - \mSquared,\; (k_1 - k_2)^2 } \comma\\
\strutTwo \mathcal{S}_{2;01101} &= \set{ k_1^2,\; (k_1 + q)^2 - \mSquared,\; k_2^2 - \mSquared,\; (k_2 + q)^2,\; (k_1 - k_2)^2 - \mSquared } \comma
\end{align}
where the binary string marks the massive lines.
Their reduction with \textsc{Kira} to a dot basis yields, besides the massless ones, two master integrals at one loop and eight at two loops, which depend on $\XOne$ alone.
We compute them from differential equations in $\ep$-factorised form as in Sec.~\ref{subsec:canonicalForm}.
The expansions in $\ep$ are iterated integrals $\chenHat_{i_1 \dots i_k}(\XOne)$ with the conventions of Eq.~\eqref{eq:chenSolution}, integrated from infinite $\XOne$, that is, from $\QSquared = 0$, over the kernels
\begin{align}
\label{eq:momentKernels}
\strutTwo \dd{\hat{\kernelForm}_1} &= -\dd{\log \XOne} \comma\\
\label{eq:momentKernelsTwo}
\strutTwo \dd{\hat{\kernelForm}_2} &= \dd{\log\frac{1 + \XOne}{\XOne}} \comma
\end{align}
and, in the non-singlet channel, elliptic ones.
Again a single elliptic sector arises, the two-loop equal-mass sunrise, whose relation to the elliptic functions of the coefficient functions we discuss in App.~\ref{app:ellipticMoments}.
The boundary constants follow from the expansion by subgraphs~\cite{Smirnov:2002pj} for vanishing $\QSquared$, in which all integrals factorise into massless two-point functions and massive vacuum integrals.
\subsection{Moments of the Coefficient Functions}
\label{subsec:momentResults}
At the Born level, only the quark channel contributes, and its moments are, for all $N$,
\begin{align}
\label{eq:momentsTreeCCQuark}
\strutThree C^{(0)}_{2,\partonQuark}(N) &= \frac{1}{(1 + \XOne)^{N - 1}} \comma\\
\strutThree C^{(0)}_{L,\partonQuark}(N) &= \frac{\XOne}{(1 + \XOne)^N} \stop
\end{align}
At NLO, we present the moments as expansions for small $\XOne$, with the logarithm $\logXi = \log\XOne$.
For the quark coefficient functions of $F_2$ and $F_L$, the second and fourth moments are
\begin{align}
\label{eq:momentsCCQuark}
\strutThree C^{(1)}_{2,\partonQuark}(2) &= \colCF \Big[ \frac{1}{3} + \XOne \Big( {-}\frac{8}{3} - 6\, \logXi \Big) \Big] + \order{\XOne^2} \comma\\
\strutThree C^{(1)}_{2,\partonQuark}(4) &= \colCF \Big[ \frac{91}{20} + \XOne \Big( {-}\frac{1807}{60} - 18\, \logXi \Big) \Big] + \order{\XOne^2} \comma\\
\strutThree C^{(1)}_{L,\partonQuark}(2) &= \colCF \Big[ \frac{4}{3} + \XOne \Big( 1 + 6\, \logXi \Big) \Big] + \order{\XOne^2} \comma\\
\strutThree C^{(1)}_{L,\partonQuark}(4) &= \colCF \Big[ \frac{4}{5} + \XOne \Big( \frac{497}{60} + 6\, \logXi \Big) \Big] + \order{\XOne^2} \comma
\end{align}
whilst for the gluon coefficient functions we find
\begin{align}
\label{eq:momentsCCGluon}
\strutThree C^{(1)}_{2,\partonGluon}(2) &= \colTF \Big[ {-}1 - \frac{2}{3}\, \logXi + \XOne \Big( \frac{7}{3} + \frac{2}{3}\, \logXi \Big) \Big] + \order{\XOne^2} \comma\\
\strutThree C^{(1)}_{2,\partonGluon}(4) &= \colTF \Big[ {-}\frac{133}{90} - \frac{11}{30}\, \logXi + \XOne \Big( \frac{37}{10} + \frac{3}{10}\, \logXi \Big) \Big] + \order{\XOne^2} \comma\\
\strutThree C^{(1)}_{L,\partonGluon}(2) &= \colTF \Big[ \frac{4}{3} + \XOne \Big( \frac{1}{3} + 2\, \logXi \Big) \Big] + \order{\XOne^2} \comma\\
\strutThree C^{(1)}_{L,\partonGluon}(4) &= \colTF \Big[ \frac{8}{15} + \XOne \Big( \frac{31}{30} + \frac{53}{30}\, \logXi \Big) \Big] + \order{\XOne^2} \stop
\end{align}
As the currents are not conserved, the OPE does not determine these moments, but those of the projected functions of Eqs.~\eqref{eq:projectedCoefficients}, \eqref{eq:projectedCoefficientsTwo}, which are at the Born level
\begin{align}
\label{eq:momentsTreeProjected}
\strutThree C'^{\,(0)}_{2,\partonQuark}(N) &= \frac{1}{(1 + \XOne)^N} \comma\\
\label{eq:momentsTreeProjectedLongitudinal}
\strutTwo C'^{\,(0)}_{L,\partonQuark}(N) &= 0 \comma
\end{align}
and at NLO
\begin{align}
\label{eq:momentsCCProjected}
\strutThree C'^{\,(1)}_{2,\partonQuark}(2) &= \colCF \Big[ \frac{1}{3} + \XOne \Big( {-}16 - 12\, \logXi \Big) \Big] + \order{\XOne^2} \comma\\
\strutThree C'^{\,(1)}_{2,\partonQuark}(4) &= \colCF \Big[ \frac{91}{20} + \XOne \Big( {-}\frac{1541}{30} - 24\, \logXi \Big) \Big] + \order{\XOne^2} \comma\\
\strutThree C'^{\,(1)}_{L,\partonQuark}(2) &= \colCF \Big[ \frac{4}{3} - 8\, \XOne \Big] + \order{\XOne^2} \comma\\
\strutThree C'^{\,(1)}_{L,\partonQuark}(4) &= \colCF \Big[ \frac{4}{5} - 8\, \XOne \Big] + \order{\XOne^2} \comma\\
\strutThree C'^{\,(1)}_{2,\partonGluon}(2) &= \colTF \Big[ {-}1 - \frac{2}{3}\, \logXi + \XOne \Big( \frac{19}{3} + \frac{10}{3}\, \logXi \Big) \Big] + \order{\XOne^2} \comma\\
\strutThree C'^{\,(1)}_{2,\partonGluon}(4) &= \colTF \Big[ {-}\frac{133}{90} - \frac{11}{30}\, \logXi + \XOne \Big( \frac{299}{45} + \frac{22}{15}\, \logXi \Big) \Big] + \order{\XOne^2} \comma\\
\strutThree C'^{\,(1)}_{L,\partonGluon}(2) &= \colTF \Big[ \frac{4}{3} + \XOne \Big( \frac{10}{3} + 4\, \logXi \Big) \Big] + \order{\XOne^2} \comma\\
\strutThree C'^{\,(1)}_{L,\partonGluon}(4) &= \colTF \Big[ \frac{8}{15} + \XOne \Big( \frac{154}{45} + \frac{8}{3}\, \logXi \Big) \Big] + \order{\XOne^2} \stop
\end{align}
For vanishing $\XOne$, both sets of moments agree.
The coefficients of $\logXi$ are then the moments of the convolution with the OME in Eq.~\eqref{eq:asymptoticGluonOneLoop}, and the constants the massless moments.

Turning to NNLO, the OPE yields the exact second moments of the projected functions.
Those of the gluon and pure-singlet functions are listed in App.~\ref{app:exactMoments}, whilst the non-singlet ones contain, apart from the part proportional to $\flvNL$, the elliptic functions of App.~\ref{app:ellipticMoments}.
For the comparison, we have integrated our coefficient functions numerically, including the coefficients of the distributions, the final states with three heavy quarks and the antiquark contributions.
At NLO, the moments agree with the expressions above, and at NNLO, within the numerical accuracy, with the results of the OPE in Tab.~\ref{tab:moments}.
Two computations that share neither integral families nor master integrals thus agree.
\begin{table}[tb]
\centering
\small
\setlength{\tabcolsep}{4.5pt}
\begin{tabular}{c r r r r r r}
\toprule
$\XOne$ & $C'^{\,(2)}_{2,\partonGluon}$ & $C'^{\,(2)}_{L,\partonGluon}$ & $C'^{\,(2),\nonSinglet}_{2,\partonQuark}$ & $C'^{\,(2),\nonSinglet}_{L,\partonQuark}$ & $C'^{\,(2),\pureSinglet}_{2,\partonQuark}$ & $C'^{\,(2),\pureSinglet}_{L,\partonQuark}$ \\
\midrule
$10^{-3}$ & $82.35415466$ & $17.04584624$ & $-35.12473805$ & $47.08062223$ & $-24.86548880$ & $-3.807650970$ \\
$10^{-2}$ & $39.96058841$ & $15.12549806$ & $9.837685860$ & $44.87270872$ & $-11.01598615$ & $-3.288596010$ \\
$10^{-1}$ & $8.359375146$ & $9.321911464$ & $92.14647612$ & $34.08767629$ & $-2.512360420$ & $-1.718649890$ \\
\bottomrule
\end{tabular}
\caption{\small Second moments at NNLO of the projected coefficient functions of Eqs.~\eqref{eq:projectedCoefficients}, \eqref{eq:projectedCoefficientsTwo} at $\mu_R^2 = \mu_F^2 = \QSquared$, for $\colCA = 3$, $\colCF = 4/3$, $\colTF = 1/2$, $\flvNL = 3$ and $\flvNH = 1$, from the OPE.}
\label{tab:moments}
\end{table}

\section{Results}
\label{sec:results}
\subsection{Structure}
\label{subsec:structure}
All coefficient functions are iterated integrals over the kernels of App.~\ref{app:kernels}.
We provide them in ancillary files, together with series at threshold and, for the gluon, pure-singlet and $\flvNL$ non-singlet functions, the leading power for small mass.
To illustrate their complexity, the analytic structure of the NNLO coefficient functions is summarised in Tab.~\ref{tab:structure}.
\begin{table}[tb]
\centering
\setlength{\tabcolsep}{4pt}
\begin{tabular}{l c l l c c}
\toprule
function & $n_\mathrm{Q}$ & distributions & roots & kernels & weight \\
\midrule
$C^{(2)}_{i,\partonGluon}$ & 1 & -- & $\squareRoot_{2,+}$, $\squareRoot_{2,-}$ & 12 & 3 \\
\midrule
$C^{(2),\pureSinglet}_{i,\partonQuark}$ & 1 & -- & -- & 7 & 3 \\
\midrule
$C^{(2),\nonSinglet}_{i,\partonQuark}$ & 1 & $\FDelta{y}$, $\big[ \log^k y / y \big]_+$ with $k \leq 3$ & -- & 10 & 4 \\
$C^{(2),\nonSinglet}_{i,\bar{\partonQuark}}$ & 1 & -- & $\squareRoot_{1,+}$ & 11 & 3 \\
$C^{(2),\nonSinglet}_{i,\partonQuark}$ & 3 & -- & $\squareRoot_{1,-}$, $\squareRoot_{3}$ & 10 + 5 & 2 \\
\bottomrule
\end{tabular}
\caption{\small Analytic structure of the coefficient functions at NNLO: number $n_\mathrm{Q}$ of heavy quarks in the final state, distributions, roots of Eqs.~\eqref{eq:roots}-\eqref{eq:rootsLast}, number of kernels of App.~\ref{app:kernels} in the iterated integrals, with the five elliptic ones counted separately, and highest weight, for three heavy quarks without the factor $\sqrt{3}\, \pi$.}
\label{tab:structure}
\end{table}
Square roots occur only in the gluon channel, in the antiquark contributions and in the final state with three heavy quarks, whilst elliptic kernels are confined to the latter.
\subsection{Limit of Large Virtualities}
\label{subsec:largeVirtualities}
The limit $\QSquared \gg \mSquared$ is of particular interest, since the coefficient functions then factorise into massive OMEs~\cite{Buza:1995ie,Bierenbaum:2007qe,Bierenbaum:2009mv} and massless coefficient functions~\cite{Zijlstra:1992qd,Moch:1999eb}.
Following Ref.~\cite{Buza:1995ie}, we denote the former by $A_{jk}$ and the latter, for one light flavour, by $\tilde{C}_{i,k}$, and expand both in $\aStrongRen$ like Eq.~\eqref{eq:coefficientExpansion}.
Expanding our results for small $\XOne$ at fixed $z < 1$, we find for $F_1$, $F_2$ and $F_L$
\begin{align}
\label{eq:asymptoticGluonOneLoop}
\strutThree C^{(1)}_{i,\partonGluon} &= \frac{1}{2}\, \omeMassive[(1)]{\mathrm{Q}\partonGluon} \otimes \coefMassless[(0)]{i,\partonQuark} + \coefMassless[(1)]{i,\partonGluon} + \order{\XOne} \comma\\
\label{eq:asymptoticGluonTwoLoop}
\strutThree C^{(2)}_{i,\partonGluon} &= \frac{1}{2} \Big[ \omeMassive[(2)]{\mathrm{Q}\partonGluon} \otimes \coefMassless[(0)]{i,\partonQuark} + \omeMassive[(1)]{\mathrm{Q}\partonGluon} \otimes \coefMassless[(1)]{i,\partonQuark} \Big] + \coefMassless[(2)]{i,\partonGluon} + \order{\XOne} \comma\\
\label{eq:asymptoticPureSinglet}
\strutThree C^{(2),\pureSinglet}_{i,\partonQuark} &= \frac{1}{2}\, \omeMassive[(2),\pureSinglet]{\mathrm{Q}\partonQuark} \otimes \coefMassless[(0)]{i,\partonQuark} + \coefMassless[(2),\pureSinglet]{i,\partonQuark} + \order{\XOne} \comma
\end{align}
with the OME
\begin{equation}
\label{eq:matrixElementOneLoop}
\omeMassive[(1)]{\mathrm{Q}\partonGluon} = -4\, \colTF \big[ z^2 + (1 - z)^2 \big]\, \logXi \stop
\end{equation}
The factor of one half arises because only one of the two segments of the quark loop between the currents is heavy.
In $F_3$, the massless terms are absent, and the OME terms change their sign.

The non-singlet channel behaves differently.
Here the sum over the final states and over the quark and antiquark functions approaches the massless function, and only the closed heavy-quark loop retains the mass,
\begin{equation}
\label{eq:asymptoticNonSinglet}
C^{(2),\nonSinglet}_{i,\partonQuark} \Big|_{\flvNH} = \flvNH \Big[ \coefMassless[(2),\nonSinglet]{i,\partonQuark} \Big|_{\flvNL} + \omeMassive[(2),\nonSinglet]{\partonQuark\partonQuark,\mathrm{Q}} \otimes \coefMassless[(0)]{i,\partonQuark} - \frac{4}{3}\, \colTF\, \logXi\, \coefMassless[(1)]{i,\partonQuark} \Big] + \order{\XOne} \comma
\end{equation}
where the subscripts denote the coefficients of $\flvNH$ and $\flvNL$, and the last term is due to the decoupling of Eq.~\eqref{eq:decoupling}.
With the OMEs of~\cite{Buza:1995ie}, where the factor $16 + 16 z^2$ in the $\colCA \colTF$ part of Eq.~(C.2) should read $16 z + 16 z^2$~\cite{Bierenbaum:2007qe}, the relations of the gluon and pure-singlet channels hold exactly, whilst those of the non-singlet channel have been verified numerically.
At fixed $z < 1$, these relations do not test the coefficients of the distributions, which are covered by the moments of Sec.~\ref{subsec:momentResults}.
In contrast, the non-transverse coefficient functions
\begin{align}
\label{eq:nonTransverseCoefficients}
\strutThree C'_{4,k} &= C_{4,k} + \frac{1}{2}\, C_{1,k} - \frac{1}{4}\, C_{2,k} \comma\\*
\strutThree C'_{5,k} &= C_{5,k} - C_{2,k} \comma
\end{align}
have no counterpart for massless quarks.
They are power corrections of $\order{\XOne}$ in every channel, beginning at the Born level with
\begin{align}
\label{eq:nonTransverseTree}
\strutThree C'^{\,(0)}_{4,\partonQuark} &= -\frac{\XOne}{4}\, \FDelta{y} \comma\\
\strutThree C'^{\,(0)}_{5,\partonQuark} &= -\XOne\, \FDelta{y} \stop
\end{align}
At NLO and fixed $z < 1$, their expansions read for the gluon channel
\begin{align}
\label{eq:expansionGluonOneFour}
\strutThree C'^{\,(1)}_{4,\partonGluon} &= \colTF \XOne\, \bigg[ {-}(1 + 2z - 2z^2)\, \chen_{9} + 2 z (1 - z) + \frac{1}{2} (1 + 6z - 6z^2)\, \logXi \bigg] + \order{\XOne^2} \comma\\
\label{eq:expansionGluonOneFive}
\strutThree C'^{\,(1)}_{5,\partonGluon} &= \colTF \XOne\, \bigg[ {-}4\, \chen_{9} + 2 (1 + 2z - 2z^2)\, \logXi \bigg] + \order{\XOne^2} \stop
\end{align}
\relax%
and for the quark channel
\begin{align}
\label{eq:expansionQuarkOneFour}
\strutThree C'^{\,(1)}_{4,\partonQuark} &= \colCF \XOne\, \bigg[ {-}\frac{1 + z^2}{2(1 - z)}\, \chen_{9} + \frac{1 + 6z^2}{4(1 - z)} \bigg] + \order{\XOne^2} \comma\\
\label{eq:expansionQuarkOneFive}
\strutThree C'^{\,(1)}_{5,\partonQuark} &= \colCF \XOne\, \bigg[ {-}\frac{2 (1 + z^2)}{1 - z}\, \chen_{9} + \frac{1 + 2z + 2z^2}{1 - z} \bigg] + \order{\XOne^2} \stop
\end{align}
\relax%
with the iterated integral $\chen_9 = \log(\bjorkenInv - 1)$ along the line $\XOne = 0$.
In the massless limit, these functions thus vanish as required.

At NNLO, we have expanded the gluon, pure-singlet and $\flvNL$ non-singlet functions analytically as well.
To this end, we deform the path $\gamma$ of Eq.~\eqref{eq:chenSolution} into one that leaves the corner $(\bjorkenInv, \XOne) = (1, 0)$ along the line $\XOne = 0$, which is possible because the coefficient functions depend only on the homotopy class of the path.
On this line, the kernels of App.~\ref{app:kernels} reduce to $\dd{\log\bjorkenInv}$, $\dd{\log(\bjorkenInv - 1)}$ and $\dd{\log(\bjorkenInv + 1)}$, with the labels $2$, $9$ and $11$.
The corner then yields the constants, the line the iterated integrals over these three kernels, and the remaining integration over $\XOne$ the powers of $\XOne$ and $\logXi$.
We provide the resulting leading powers, which for $F_4'$ and $F_5'$ are again of $\order{\XOne}$, in the ancillary files.

The relations for large virtualities describe the leading power in $\XOne$, whereas the exact results resolve the final states.
In the $\flvNH$ part of $C^{(2),\nonSinglet}_{2,\partonQuark}$, the heavy-quark loop is virtual for $n_\mathrm{Q} = 1$ and cut for $n_\mathrm{Q} = 3$, with the second moments
\begin{align}
\strutThree C^{(2),\nonSinglet}_{2,\partonQuark}(2) \Big|_{\flvNH,\, n_\mathrm{Q} = 1} &= \colCF \colTF \Big[ \frac{8}{9}\, \logXi^3 + \frac{76}{9}\, \logXi^2 + \order{\logXi} \Big] \comma\\
\strutThree C^{(2),\nonSinglet}_{2,\partonQuark}(2) \Big|_{\flvNH,\, n_\mathrm{Q} = 3} &= \colCF \colTF \Big[ {-}\frac{8}{9}\, \logXi^3 - \frac{92}{9}\, \logXi^2 + \order{\logXi} \Big] \stop
\end{align}
Each carries a cubic logarithm absent from the OME, which is inclusive over the final states.
In their sum the cubic logarithms cancel, as the Kinoshita--Lee--Nauenberg theorem~\cite{Kinoshita:1962ur,Lee:1964is,Sterman:1976jh,Kinoshita:1977dd} requires for mass singularities of the final state.
Only this sum approaches Eq.~\eqref{eq:asymptoticNonSinglet}, distributions included, up to power corrections of $\order{\XOne}$.
These amount to 3\% of the second moment at $\XOne = 10^{-2}$ but to 47\% at $\XOne = 10^{-1}$, that is, for charm at $Q \approx 15$ and $5\,\mathrm{GeV}$, and grow with $N$.
\subsection{Comparison with Analytic Results}
\label{subsec:fixedOrder}
Several parts of our results can be compared with earlier work.
We begin with NLO, where our coefficient functions agree with those of~\cite{Gottschalk:1980rv,Gluck:1996ve,Blumlein:2011zu,Kretzer:2002fr}, including those of $F_4$ and $F_5$.
The only discrepancies are misprints.
In Tab.~1 of the preprint version of~\cite{Gottschalk:1980rv}, the coefficient $A_2$ should read $K_A$, as noted in~\cite{Gluck:1996ve}, and $A_5$ should read $(\lambda - 1 - K_A)/\lambda$, as confirmed by~\cite{Kretzer:2002fr}.
The term $\pi^3/3$ in Eq.~(A3) of the preprint version of~\cite{Gluck:1996ve} should itself read $\pi^2/3$.
Furthermore, the gluon polarisations of~\cite{Gottschalk:1980rv} are to be averaged in $\dim$ dimensions.

At NNLO, the functions of $F_2$ and $F_3$ are known for large virtualities from~\cite{Buza:1997mg,Blumlein:2014fqa}, and those of $F_2$, $F_L$ and $F_3$ with the full mass dependence from~\cite{Caola:2026kvl}, whose elliptic functions are related to ours by Eq.~\eqref{eq:methodTranscendentalRelation}.
Our gluon and pure-singlet functions agree with those of~\cite{Blumlein:2014fqa}, once the constant $-18$ in the $\colCF \colTF$ part of Eq.~(C.11) of its arXiv version is replaced by $+18$.
The functions of $F_3$ for the current combinations $W^+ + W^-$ and $W^+ - W^-$ in its Eqs.~(C.8) and~(C.9) have to be interchanged, as the Gross-Llewellyn Smith sum rule shows.
For the terms of $F_3$ that contain the OMEs, our sign is that of~\cite{Blumlein:2014fqa}, which is opposite to the one in Eqs.~(A.17)-(A.19) of~\cite{Buza:1997mg}.

The comparison with~\cite{Caola:2026kvl} requires the conversion of the coupling with Eq.~\eqref{eq:decoupling}.
With one heavy quark in the final state, we then find agreement.
Only the sign of the antiquark contribution to $F_3$ in its Eq.~(6.10) is opposite to the one required by the massless limit, in which our antiquark functions of $F_2$, $F_L$ and $F_3$ reproduce the differences of the even and odd moments given in~\cite{Moch:2007rq}.
With three heavy quarks, its series for small mass agrees with our results, whereas its threshold series does so only if the symbol $x_{r,3}$ of the ancillary file is read as $1 + \log[1 + y/(9\XOne)]$, the counterpart of the variable of the former series.
This reading is inferred from the comparison and not stated in~\cite{Caola:2026kvl}.

As a further consistency check, the results satisfy the Adler and Gross-Llewellyn Smith sum rules~\cite{Adler:1965ty,Gross:1969jf,Larin:1991tj}, the former with the full dependence on the heavy-quark mass.
Finally, we consider the region close to the threshold of the final state with one heavy quark, where soft-gluon emission dominates the quark functions.
With the coefficient $b_i$ of $\FDelta{y}$ at the Born level, we find
\begin{align}
\label{eq:softOneLoop}
\strutThree C^{(1)}_{i,\partonQuark} &= \colCF\, b_i \bigg\{ 8 \left[ \frac{\log y}{y} \right]_+ - 4 \bigg[ 1 + \log\frac{\XOne}{(1 + \XOne)^2} \bigg] \left[ \frac{1}{y} \right]_+ \bigg\} + \order{\FDelta{y}} \comma\\
\label{eq:softTwoLoop}
\strutThree C^{(2)}_{i,\partonQuark} &= \colCF\, b_i \bigg\{ 32\, \colCF \left[ \frac{\log^3 y}{y} \right]_+ \nonumber\\*
\strutThree &\phantom{{}={}} \quad {} - 8 \bigg[ \betaFunction{0}(\flvNL) + 6\, \colCF + 6\, \colCF \log\frac{\XOne}{(1 + \XOne)^2} \bigg] \left[ \frac{\log^2 y}{y} \right]_+ \bigg\} + \order{\left[ \frac{\log y}{y} \right]_+} \comma
\end{align}
in exact agreement with the expansion of the resummed exponent of~\cite{Corcella:2003ib}, for every structure function with a Born term.
\subsection{Numerical Comparison}
\label{subsec:threshold}
\begin{figure}[p]
\centering
\includegraphics[width=0.995\textwidth]{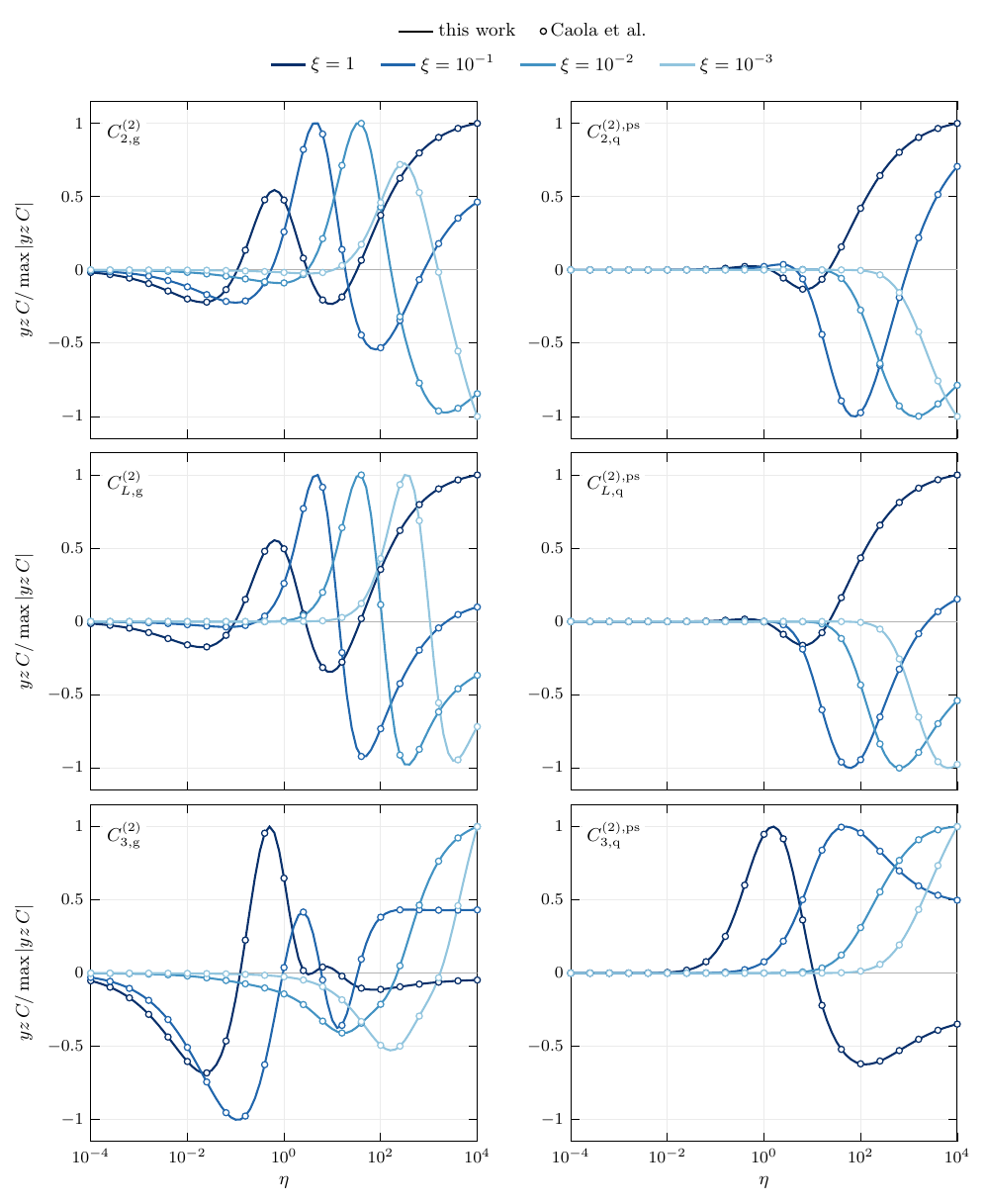}
\caption{\small Gluon and pure-singlet coefficient functions at NNLO with one heavy quark in the final state ($\mu_R^2 = \mu_F^2 = \QSquared$), multiplied by $y z$, with $y$ of Eq.~\eqref{eq:thresholdVariable}, and normalised to their largest absolute value, for four values of $\XOne$ from dark to light: this work (lines) and~\cite{Caola:2026kvl} (circles), as functions of $\eta$ of Eq.~\eqref{eq:tableEnergy}. From top to bottom: structure functions $F_2$, $F_L$ and $F_3$, with the gluon channel on the left and the pure-singlet channel on the right.}
\label{fig:oneHeavyQuark}
\end{figure}

Since the numerical results of~\cite{Berger:2016inr,Gao:2017kkx}, for which interpolation grids exist, refer to cross sections, they cannot be compared with our coefficient functions directly.
We therefore turn to~\cite{Caola:2026kvl} and compare at the four mass ratios $\XOne = 10^{-3}$, $10^{-2}$, $10^{-1}$ and $1$, with ten values per decade of the variable
\begin{equation}
\label{eq:tableEnergy}
\eta = \frac{(\hat{p} + q)^2}{n_\mathrm{Q}^2\, \mSquared} - 1
\end{equation}
between $10^{-4}$ and $10^4$.
For the gluon and pure-singlet functions, which have one heavy quark in the final state, the two analytic results agree over the whole range, as shown in Fig.~\ref{fig:oneHeavyQuark}.
Most of the functions change their sign, in the gluon channel up to four times, and their structures move towards larger $\eta$ with decreasing $\XOne$, as they arise at fixed $z$.

\begin{figure}[p]
\centering
\includegraphics[width=0.995\textwidth]{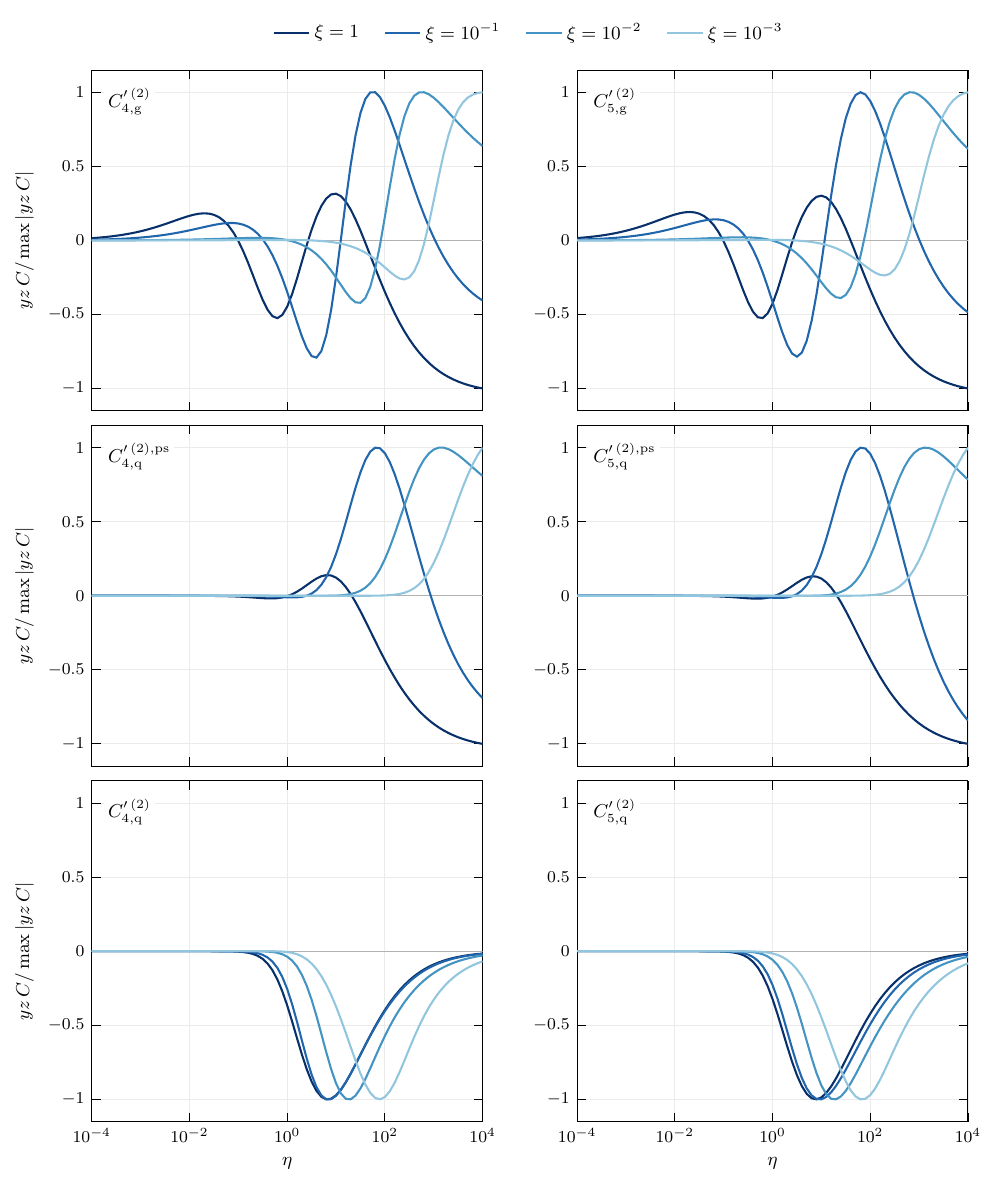}
\caption{\small Non-transverse coefficient functions $C'_{4,k}$ (left) and $C'_{5,k}$ (right) at NNLO ($\mu_R^2 = \mu_F^2 = \QSquared$), multiplied by $y z$, with $y$ of Eq.~\eqref{eq:thresholdVariable}, and normalised to their largest absolute value, for four values of $\XOne$ from dark to light. From top to bottom: gluon and pure-singlet channels with one heavy quark in the final state and non-singlet channel with three heavy quarks. The functions are shown against $\eta$ of Eq.~\eqref{eq:tableEnergy}, which vanishes at the threshold of the respective final state. The normalisation removes the decrease of their size with $\XOne$.}
\label{fig:nonTransverse}
\end{figure}

No other results are available at NNLO for the non-transverse functions, which are shown in Fig.~\ref{fig:nonTransverse}.
Without the normalisation of the figure, their size decreases with $\XOne$, as expected for power corrections, and the contributions of the final state with three heavy quarks are the smallest.

\clearpage
\section{Conclusions and Outlook}
\label{sec:outlook}
Heavy-quark production in CC DIS has been computed here at NNLO analytically, with the full dependence on the heavy-quark mass.
The results cover all five unpolarised structure functions in the gluon and quark channels, including the final states with three heavy quarks.
In particular, the functions of $F_4$ and $F_5$ are new.
Together with the NLO results for NC DIS~\cite{Klann:2026nc}, which are obtained from similar two-loop amplitudes, the present NNLO calculation completes the two-loop contributions to the unpolarised coefficient functions for the production of a single heavy flavour from massless initial-state partons in CC and NC DIS.

The partonic cross sections follow from the unitarity cuts of the forward amplitude, whose integrals we reduce to master integrals and compute from $\ep$-factorised differential equations with boundary conditions determined in closed form.
All results are iterated integrals over twenty-nine of the forty-one kernels of these equations.
A single sector, the equal-mass sunrise of the three-heavy-quark final state, is elliptic.
Numerous checks support these results.
All poles cancel analytically, the amplitudes are independent of the gauge parameter, the results of the vector and axial-vector currents coincide, and the non-transverse functions $F_4'$ and $F_5'$ are power corrections for small mass.
Moreover, the results reproduce the factorised form at large virtualities, the soft-gluon terms at threshold, the sum rules and the exact second moments obtained from the operator product expansion.
A thorough comparison with the literature shows agreement with the analytic results at NLO~\cite{Gottschalk:1980rv,Gluck:1996ve,Blumlein:2011zu,Kretzer:2002fr}, with those at NNLO for large virtualities~\cite{Blumlein:2014fqa} and with those for $F_2$, $F_L$ and $F_3$ with the full mass dependence~\cite{Caola:2026kvl}, including the threshold series for three heavy quarks once its variable $x_{r,3}$ is read as $1 + \log[1 + y/(9\xi)]$, up to the misprints listed in Sec.~\ref{subsec:fixedOrder}.

For phenomenological applications, in particular the determination of the strange-quark distribution, a fast numerical implementation of the coefficient functions is required.
It may be based on expansions around threshold and for small mass, or on interpolation grids generated from the exact results.
Polarised scattering is treated in future work.

Natural extensions are two heavy flavours of different mass and the combination with the results for heavy quarks in the initial state~\cite{Kudashkin:2026uaf}. At next-to-next-to-next-to-leading order (N$^3$LO), elliptic functions will again enter through the three-loop integrals.
As App.~\ref{app:ellipticMoments} shows, the Mellin moments inherit the elliptic structure of the coefficient functions, in which the equal-mass sunrise supplies the only elliptic curve.
We therefore expect this curve to govern the elliptic structure at N$^3$LO predominantly, as no new geometry enters the Mellin moments for one mass~\cite{Klann:2026zuu}.

\section*{Acknowledgements}
We thank Christoph Dlapa and Kay Sch\"onwald for discussions and for collaboration on related work.
This work has been supported by the European Research Council (ERC) under the ERC Advanced Grant 101095857 {\it Conformal-EIC}.

\appendix

\renewcommand{\theequation}{\ref{app:kernels}.\arabic{equation}}
\setcounter{equation}{0}
\renewcommand{\thefigure}{\ref{app:kernels}.\arabic{figure}}
\setcounter{figure}{0}
\renewcommand{\thetable}{\ref{app:kernels}.\arabic{table}}
\setcounter{table}{0}
\section{Integration Kernels}
\label{app:kernels}
We list here the forty-one kernels of the connection of Eq.~\eqref{eq:connection}.
Their labels $i$ are shared with the corresponding two-loop NC DIS computation~\cite{Klann:2026nc} and are therefore not consecutive.
The eighteen polynomial kernels are
\begin{equation}
\label{eq:polynomialKernels}
\dd{\kernelForm_i} = \dd{\log \kernelZ_i} \comma
\end{equation}
with the polynomials $\kernelZ_i$ of Tab.~\ref{tab:kernelsPolynomial}, and the fourteen algebraic kernels are
\begin{equation}
\label{eq:algebraicKernels}
\dd{\kernelForm_i} = \dd{\log\frac{\kernelX_i - \kernelY_i}{\kernelX_i + \kernelY_i}} \comma
\end{equation}
with the entries $\kernelX_i$ and $\kernelY_i$ of Tab.~\ref{tab:kernelsAlgebraic}.
Twenty-nine of the forty-one kernels occur in the coefficient functions: the twenty-four marked by a star in the tables and the elliptic kernels with the labels $74$ to $78$.

\begin{table}[p]
\centering
\renewcommand{\arraystretch}{1.08}
\begin{tabular}{@{}>{\centering\arraybackslash}p{\dimexpr 0.12\textwidth - 0.48\tabcolsep\relax} >{\raggedright\arraybackslash}p{\dimexpr 0.68\textwidth - 2.72\tabcolsep\relax} >{\centering\arraybackslash}p{\dimexpr 0.20\textwidth - 0.80\tabcolsep\relax}@{}}
\toprule
$i$ & $\kernelZ_i$ & in results \\
\midrule
$1$ & $\XOne$ & $\ast$ \\
$2$ & $\bjorkenInv$ & $\ast$ \\
$3$ & $1 + \XOne$ & $\ast$ \\
$6$ & $1 - \XOne$ & $\ast$ \\
$7$ & $1 + 2\XOne$ & $\ast$ \\
$9$ & $\bjorkenInv - 1$ & $\ast$ \\
$10$ & $\bjorkenInv + \XOne$ & $\ast$ \\
$11$ & $\bjorkenInv + 1 + \XOne$ & $\ast$ \\
$12$ & $\bjorkenInv - \XOne$ & $\ast$ \\
$14$ & $\bjorkenInv - 1 - \XOne$ & $\ast$ \\
$18$ & $\bjorkenInv - 1 - 9\XOne$ &  \\
$20$ & $\bjorkenInv + 2\XOne\bjorkenInv + 1 + \XOne$ &  \\
$23$ & $\bjorkenInv + 2\XOne\bjorkenInv - 1 - \XOne$ & $\ast$ \\
$25$ & $\bjorkenInv + \XOne\bjorkenInv - 4\XOne$ &  \\
$28$ & $\bjorkenInv^2 - 4\XOne\bjorkenInv + 4\XOne + 4\XOne^2$ &  \\
$29$ & $\bjorkenInv^2 + 4\XOne\bjorkenInv + 4\XOne + 4\XOne^2$ &  \\
$30$ & $\bjorkenInv^2 + 2\bjorkenInv - 2\XOne\bjorkenInv + 1 + 2\XOne + \XOne^2$ &  \\
$31$ & $\bjorkenInv^2 - 2\bjorkenInv + 2\XOne\bjorkenInv + 1 + 2\XOne + \XOne^2$ &  \\
\bottomrule
\end{tabular}
\caption{\small Polynomials $\kernelZ_i$ of the eighteen polynomial kernels of Eq.~\eqref{eq:polynomialKernels}, labelled as in the results. A star marks the kernels that occur in the coefficient functions.}
\label{tab:kernelsPolynomial}
\vspace{1em}
\renewcommand{\arraystretch}{1.08}
\begin{tabular}{@{}>{\centering\arraybackslash}p{\dimexpr 0.10\textwidth - 0.60\tabcolsep\relax} >{\raggedright\arraybackslash}p{\dimexpr 0.50\textwidth - 3.00\tabcolsep\relax} >{\raggedright\arraybackslash}p{\dimexpr 0.20\textwidth - 1.20\tabcolsep\relax} >{\centering\arraybackslash}p{\dimexpr 0.20\textwidth - 1.20\tabcolsep\relax}@{}}
\toprule
$i$ & $\kernelX_i$ & $\kernelY_i$ & in results \\
\midrule
$41$ & $\bjorkenInv$ & $\squareRoot_{1,-}$ & $\ast$ \\
$42$ & $\bjorkenInv - 2\XOne$ & $\squareRoot_{1,-}$ & $\ast$ \\
$43$ & $\bjorkenInv + 2 + 2\XOne$ & $\squareRoot_{1,-}$ &  \\
$44$ & $\bjorkenInv$ & $\squareRoot_{1,+}$ & $\ast$ \\
$45$ & $\bjorkenInv + 2\XOne$ & $\squareRoot_{1,+}$ & $\ast$ \\
$46$ & $\bjorkenInv - 2 - 2\XOne$ & $\squareRoot_{1,+}$ & $\ast$ \\
$47$ & $\bjorkenInv + 1 + \XOne$ & $\squareRoot_{2,+}$ & $\ast$ \\
$48$ & $\bjorkenInv - 1 - \XOne$ & $\squareRoot_{2,+}$ & $\ast$ \\
$49$ & $\bjorkenInv + 1 + \XOne$ & $\squareRoot_{2,-}$ & $\ast$ \\
$50$ & $\bjorkenInv - 1 + \XOne$ & $\squareRoot_{2,-}$ & $\ast$ \\
$56$ & $\bjorkenInv + \XOne\bjorkenInv$ & $\squareRoot_{3}$ & $\ast$ \\
$57$ & $\bjorkenInv + 3\XOne\bjorkenInv$ & $\squareRoot_{3}$ & $\ast$ \\
$58$ & $\XOne\bjorkenInv - \bjorkenInv$ & $\squareRoot_{3}$ & $\ast$ \\
$70$ & $\bjorkenInv^2 + \XOne\bjorkenInv^2 - 4\XOne\bjorkenInv - 2\XOne^2\bjorkenInv + 2\XOne + 2\XOne^2$ & $\squareRoot_{1,-} \squareRoot_{3}$ & $\ast$ \\
\bottomrule
\end{tabular}
\caption{\small Entries $\kernelX_i$ and $\kernelY_i$ of the fourteen algebraic kernels of Eq.~\eqref{eq:algebraicKernels}, with the roots of Eqs.~\eqref{eq:roots}--\eqref{eq:rootsLast}. Labels and stars are those of Tab.~\ref{tab:kernelsPolynomial}.}
\label{tab:kernelsAlgebraic}
\end{table}

The nine elliptic kernels contain the period $\period_0(\sunriseVariable)$ and, in six cases, the function $\transcendental$ of Eq.~\eqref{eq:methodTranscendental}.
On the path of Eq.~\eqref{eq:thresholdLine}, the variable $\sunriseVariable$ of Eq.~\eqref{eq:sunriseVariable} is constant along the threshold, and $\XOne$ is constant afterwards.
We therefore write the kernels as differentials of $\sunriseVariable$ at fixed $\XOne$, whilst the ancillary files also contain the components along the threshold for those in the results,
\begin{align}
\label{eq:ellipticKernels}
\strutThree \dd{\kernelForm_{72}} &= \frac{1}{\sunriseVariable\,(1 - \sunriseVariable)\,(1 - 9\sunriseVariable)\,\period_0^2} \dd{\sunriseVariable} \comma\\
\strutThree \dd{\kernelForm_{73}} &= {-}\bigg[ \frac{3\,\transcendental}{\period_0^2} + \frac{(1 + \XOne)\,(3\sunriseVariable^2 - 9\XOne \sunriseVariable^2 + 5\XOne \sunriseVariable + \XOne^2)}{\XOne\,\sunriseVariable\,\squareRoot_{3}\,\period_0} \bigg] \frac{\dd{\sunriseVariable}}{\sunriseVariable\,(1 - \sunriseVariable)\,(1 - 9\sunriseVariable)} \comma\\
\strutThree \dd{\kernelForm_{74}} &= {-}\bigg[ \period_0 + \frac{3\XOne\,(1 + \XOne)\,\transcendental}{4\sunriseVariable\,\squareRoot_{3}} \bigg] \frac{\dd{\sunriseVariable}}{\sunriseVariable} \comma\\
\strutThree \dd{\kernelForm_{75}} &= {-}\frac{(1 - 9\sunriseVariable)\,\period_0}{\sunriseVariable\,(1 - \sunriseVariable)} \dd{\sunriseVariable} \comma\\
\strutThree \dd{\kernelForm_{76}} &= {-}\bigg[ \frac{(\sunriseVariable + 2\XOne - \XOne \sunriseVariable)\,\period_0}{\XOne} + \frac{(1 + \XOne)\,(\sunriseVariable + 2\XOne - 3\XOne \sunriseVariable)\,\transcendental}{\sunriseVariable\,\squareRoot_{3}} \bigg] \frac{\dd{\sunriseVariable}}{\sunriseVariable\,(1 - \sunriseVariable)} \comma\\
\strutThree \dd{\kernelForm_{77}} &= {-}\bigg[ \frac{(10\sunriseVariable + 9\XOne \sunriseVariable + 7\XOne + 14\XOne^2)\,\period_0}{3} + \frac{4\XOne\,(1 + \XOne)\,(\sunriseVariable + \XOne + 2\XOne^2)\,\transcendental}{\sunriseVariable\,\squareRoot_{3}} \bigg] \frac{\dd{\sunriseVariable}}{\sunriseVariable\,P_{5}} \comma\\
\strutThree \dd{\kernelForm_{78}} &= {-}\bigg[ \frac{\period_0\,P_{1}}{2\XOne} + \frac{3\,(1 + \XOne)\,\transcendental\,P_{2}}{\sunriseVariable\,\squareRoot_{3}} \bigg] \frac{\dd{\sunriseVariable}}{\sunriseVariable^2\,(1 - \sunriseVariable)\,P_{5}\,\squareRoot_{1,-}} \comma\\
\strutThree \dd{\kernelForm_{79}} &= \bigg[ \frac{\transcendental\,P_{3}}{\sunriseVariable + \XOne + \XOne^2 - 3\XOne \sunriseVariable} + \frac{(1 + \XOne)\,\period_0\,P_{4}}{3\XOne\,\sunriseVariable\,\squareRoot_{3}} \bigg] \frac{\dd{\sunriseVariable}}{\sunriseVariable\,(1 - \sunriseVariable)\,(1 - 9\sunriseVariable)} \comma\\
\label{eq:ellipticKernelsLast}
\strutThree \dd{\kernelForm_{80}} &= \frac{(1 + 3\sunriseVariable)^4\,\period_0^2}{\sunriseVariable\,(1 - \sunriseVariable)\,(1 - 9\sunriseVariable)} \dd{\sunriseVariable} \stop
\end{align}
In terms of $\sunriseVariable$, the two roots of Eqs.~\eqref{eq:roots}-\eqref{eq:rootsLast} that occur here are
\begin{align}
\label{eq:ellipticRoots}
\strutThree \squareRoot_{1,-} &= \frac{1}{\sunriseVariable} \sqrt{(\sunriseVariable + \XOne - 2\XOne\sunriseVariable)^2 + 4\XOne\sunriseVariable^2} \comma\\
\strutThree \squareRoot_{3} &= \frac{1}{\sunriseVariable} \sqrt{(1 + \XOne)(\sunriseVariable + \XOne)(\sunriseVariable + \XOne + \XOne^2 - 3\XOne\sunriseVariable)} \stop
\end{align}
The polynomials are given by
\begin{align}
\label{eq:ellipticPolynomials}
\strutTwo P_{1} &= (30\XOne^3 - 9\XOne^2 - 30\XOne - 6)\,\sunriseVariable^3 + (16\XOne^4 - 67\XOne^3 - 36\XOne^2 + 10\XOne)\,\sunriseVariable^2 \nonumber\\*
\strutTwo &\phantom{{}={}} + (21\XOne^2 + 18\XOne^3 - 32\XOne^4)\,\sunriseVariable + 7\XOne^3 + 14\XOne^4 \comma\\
\strutTwo P_{2} &= (6\XOne^3 + 3\XOne^2 - 3\XOne - 1)\,\sunriseVariable^3 + \XOne (2\XOne^3 - 8\XOne^2 - 6\XOne + 1)\,\sunriseVariable^2 \nonumber\\*
\strutTwo &\phantom{{}={}} + 3\XOne^2 (1 + \XOne - \XOne^2)\,\sunriseVariable + \XOne^3 (1 + 2\XOne) \comma\\
\strutTwo P_{3} &= (9 - 27\XOne)\,\sunriseVariable^3 + (10 + 15\XOne + 45\XOne^2)\,\sunriseVariable^2 - (3 + 21\XOne + 30\XOne^2)\,\sunriseVariable + \XOne + \XOne^2 \comma\\
\strutTwo P_{4} &= (27 - 81\XOne)\,\sunriseVariable^4 + (30 + 81\XOne)\,\sunriseVariable^3 + (99\XOne^2 - 63\XOne - 9)\,\sunriseVariable^2 - (\XOne + 90\XOne^2)\,\sunriseVariable + 7\XOne^2 \comma\\
\strutTwo P_{5} &= (2 + 3\XOne)\,\sunriseVariable + \XOne + 2\XOne^2 \stop
\end{align}%

\renewcommand{\theequation}{\ref{app:exactMoments}.\arabic{equation}}
\setcounter{equation}{0}
\renewcommand{\thefigure}{\ref{app:exactMoments}.\arabic{figure}}
\setcounter{figure}{0}
\renewcommand{\thetable}{\ref{app:exactMoments}.\arabic{table}}
\setcounter{table}{0}
\section{Exact Moments}
\label{app:exactMoments}
The exact second moments of the projected gluon and pure-singlet coefficient functions at NNLO are
\begin{align}
\label{eq:exactMomentGluonTwo}
\strutThree C'^{\,(2)}_{2,\partonGluon}(2) &= \colCF \colTF\, \bigg\{ {-}\frac{8}{9(1 + \XOne)^2}\, \logXi^2 \nonumber\\
\strutThree &\phantom{{}={}} \quad {} + \logXi \Big[ {-}\frac{4 (4 - 18\XOne - 45\XOne^2 - 76\XOne^3 - 36\XOne^4)}{9(1 + \XOne)^2}\, \chenHat_{2} \nonumber\\
\strutThree &\phantom{{}={}} \quad \qquad + \frac{4 (20 - 57\XOne - 174\XOne^2 - 108\XOne^3)}{27(1 + \XOne)^2} \Big] \nonumber\\
\strutThree &\phantom{{}={}} \quad {} + \frac{32}{15} (1 - 2\XOne)\, \big[\chenHat_{1,2,2} - \chenHat_{2,1,2} + \mzv{2} \chenHat_{2}\big] \nonumber\\
\strutThree &\phantom{{}={}} \quad - \frac{31 + 412\XOne + 731\XOne^2 + 380\XOne^3 + 192\XOne^4 + 192\XOne^5}{45\XOne^3(1 + \XOne)^2}\, \big[\chenHat_{1,2} - \mzv{2}\big] \nonumber\\
\strutThree &\phantom{{}={}} \quad + \frac{31 + 412\XOne + 731\XOne^2 + 220\XOne^3}{45\XOne^3(1 + \XOne)^2}\, \chenHat_{2,2} \nonumber\\
\strutThree &\phantom{{}={}} \quad + \frac{\XOne (1933 + 4400\XOne + 5681\XOne^2 + 2304\XOne^3)}{45(1 + \XOne)^2}\, \chenHat_{2,2} \nonumber\\
\strutThree &\phantom{{}={}} \quad - \frac{186 + 2379\XOne + 1612\XOne^2 + 13230\XOne^3 + 26970\XOne^4 + 21779\XOne^5 + 4500\XOne^6}{270\XOne^2(1 + \XOne)^2}\, \chenHat_{2} \nonumber\\
\strutThree &\phantom{{}={}} \quad - \frac{1116 + 13995\XOne + 21550\XOne^2 - 49881\XOne^3 - 75702\XOne^4 - 27000\XOne^5}{1620\XOne^2(1 + \XOne)^2} \bigg\} \nonumber\\
\strutThree &\phantom{{}={}} {} + \colCA \colTF\, \bigg\{ {-}\frac{11}{9(1 + \XOne)^2}\, \logXi^2 \nonumber\\
\strutThree &\phantom{{}={}} \quad {} + \logXi \Big[ {-}\frac{22 (2 - 3\XOne - 6\XOne^2 - 3\XOne^3)}{9(1 + \XOne)^2}\, \chenHat_{2} + \frac{134 - 297\XOne - 198\XOne^2}{27(1 + \XOne)^2} \Big] \nonumber\\
\strutThree &\phantom{{}={}} \quad {} - \frac{4}{3}\, \big[\chenHat_{1,2,2} - \chenHat_{2,1,2} + \mzv{2} \chenHat_{2}\big] \nonumber\\
\strutThree &\phantom{{}={}} \quad - \frac{29 + 438\XOne + 789\XOne^2 + 270\XOne^3 + 60\XOne^4}{45\XOne^3(1 + \XOne)^2}\, \big[\chenHat_{1,2} - \mzv{2}\big] \nonumber\\
\strutThree &\phantom{{}={}} \quad + \frac{29 + 438\XOne + 789\XOne^2 + 50\XOne^3}{45\XOne^3(1 + \XOne)^2}\, \chenHat_{2,2} \nonumber\\
\strutThree &\phantom{{}={}} \quad + \frac{\XOne (765 + 1254\XOne + 653\XOne^2 + 54\XOne^3)}{45(1 + \XOne)^2}\, \chenHat_{2,2} \nonumber\\
\strutThree &\phantom{{}={}} \quad - \frac{174 + 2541\XOne + 1788\XOne^2 + 5088\XOne^3 + 1686\XOne^4 + 3739\XOne^5 + 3060\XOne^6}{270\XOne^2(1 + \XOne)^2}\, \chenHat_{2} \nonumber\\
\strutThree &\phantom{{}={}} \quad - \frac{1044 + 14985\XOne + 16696\XOne^2 + 5763\XOne^3 - 12282\XOne^4 - 18360\XOne^5}{1620\XOne^2(1 + \XOne)^2} \bigg\} \comma\\
\label{eq:exactMomentGluonLongitudinal}
\strutThree C'^{\,(2)}_{L,\partonGluon}(2) &= \colCF \colTF\, \bigg\{ \logXi \Big[ \frac{32\XOne^2}{3}\, \chenHat_{2} + \frac{8 (1 - 4\XOne - 18\XOne^2 - 12\XOne^3)}{9(1 + \XOne)^2} \Big] \nonumber\\
\strutThree &\phantom{{}={}} \quad {} - \frac{32}{15} (1 + 3\XOne)\, \big[\chenHat_{1,2,2} - \chenHat_{2,1,2} + \mzv{2} \chenHat_{2}\big] \nonumber\\
\strutThree &\phantom{{}={}} \quad + \frac{2 (31 + 31\XOne - 40\XOne^3 - 48\XOne^4)}{15\XOne^3(1 + \XOne)}\, \big[\chenHat_{1,2} - \mzv{2}\big] \nonumber\\
\strutThree &\phantom{{}={}} \quad - \frac{2 (31 - 40\XOne^3 - 267\XOne^4 - 276\XOne^5)}{15\XOne^3}\, \chenHat_{2,2} \nonumber\\
\strutThree &\phantom{{}={}} \quad + \frac{186 + 279\XOne + 142\XOne^2 - 1330\XOne^3 - 3060\XOne^4 - 2281\XOne^5 - 500\XOne^6}{45\XOne^2(1 + \XOne)^2}\, \chenHat_{2} \nonumber\\
\strutThree &\phantom{{}={}} \quad + \frac{1116 + 1395\XOne - 340\XOne^2 + 4039\XOne^3 + 7218\XOne^4 + 3000\XOne^5}{270\XOne^2(1 + \XOne)^2} \bigg\} \nonumber\\
\strutThree &\phantom{{}={}} {} + \colCA \colTF\, \bigg\{ \logXi \Big[ \frac{44\XOne}{3}\, \chenHat_{2} - \frac{22 (2 + 9\XOne + 6\XOne^2)}{9(1 + \XOne)^2} \Big] \nonumber\\
\strutThree &\phantom{{}={}} \quad {} + \frac{58}{15\XOne^3}\, \big[\chenHat_{1,2} - \mzv{2}\big] - \frac{2 (29 - 155\XOne^4 + 4\XOne^5)}{15\XOne^3}\, \chenHat_{2,2} \nonumber\\
\strutThree &\phantom{{}={}} \quad + \frac{174 + 261\XOne - 162\XOne^2 - 1812\XOne^3 - 1984\XOne^4 - 981\XOne^5 - 340\XOne^6}{45\XOne^2(1 + \XOne)^2}\, \chenHat_{2} \nonumber\\
\strutThree &\phantom{{}={}} \quad + \frac{1044 + 1305\XOne + 3576\XOne^2 + 6923\XOne^3 + 4938\XOne^4 + 2040\XOne^5}{270\XOne^2(1 + \XOne)^2} \bigg\} \comma\\
\label{eq:exactMomentSingletTwo}
\strutThree C'^{\,(2),\pureSinglet}_{2,\partonQuark}(2) &= \colCF \colTF\, \bigg\{ \frac{8}{9(1 + \XOne)^2}\, \logXi^2 \nonumber\\
\strutThree &\phantom{{}={}} \quad {} + \logXi \Big[ \frac{16 (2 - 3\XOne - 6\XOne^2 - 3\XOne^3)}{9(1 + \XOne)^2}\, \chenHat_{2} - \frac{8 (4 - 27\XOne - 18\XOne^2)}{27(1 + \XOne)^2} \Big] \nonumber\\
\strutThree &\phantom{{}={}} \quad {} - \frac{2 (14 + 228\XOne + 459\XOne^2 + 360\XOne^3)}{45\XOne^3(1 + \XOne)^2}\, \big[\chenHat_{1,2} - \mzv{2}\big] \nonumber\\
\strutThree &\phantom{{}={}} \quad + \frac{2 (14 + 228\XOne + 459\XOne^2 + 440\XOne^3)}{45\XOne^3(1 + \XOne)^2}\, \chenHat_{2,2} \nonumber\\
\strutThree &\phantom{{}={}} \quad - \frac{2 \XOne (120 + 336\XOne + 217\XOne^2 + 36\XOne^3)}{45(1 + \XOne)^2}\, \chenHat_{2,2} \nonumber\\
\strutThree &\phantom{{}={}} \quad - \frac{84 + 1326\XOne + 2058\XOne^2 + 1623\XOne^3 + 7086\XOne^4 + 7219\XOne^5 + 1980\XOne^6}{135\XOne^2(1 + \XOne)^2}\, \chenHat_{2} \nonumber\\
\strutThree &\phantom{{}={}} \quad - \frac{504 + 7830\XOne + 14956\XOne^2 - 28077\XOne^3 - 38022\XOne^4 - 11880\XOne^5}{810\XOne^2(1 + \XOne)^2} \bigg\} \comma\\
\label{eq:exactMomentSingletLongitudinal}
\strutThree C'^{\,(2),\pureSinglet}_{L,\partonQuark}(2) &= \colCF \colTF\, \bigg\{ \logXi \Big[ {-}\frac{32\XOne}{3}\, \chenHat_{2} + \frac{16 (2 + 9\XOne + 6\XOne^2)}{9(1 + \XOne)^2} \Big] \nonumber\\
\strutThree &\phantom{{}={}} \quad {} + \frac{4 (14 + 28\XOne + 19\XOne^2)}{15\XOne^3(1 + \XOne)^2}\, \big[\chenHat_{1,2} - \mzv{2}\big] \nonumber\\
\strutThree &\phantom{{}={}} \quad - \frac{4 (14 + 5\XOne^2 - 10\XOne^3 + 55\XOne^4 + 4\XOne^5)}{15\XOne^3}\, \chenHat_{2,2} \nonumber\\
\strutThree &\phantom{{}={}} \quad + \frac{2 (84 + 126\XOne + 138\XOne^2 + 63\XOne^3 - 874\XOne^4 - 981\XOne^5 - 220\XOne^6)}{45\XOne^2(1 + \XOne)^2}\, \chenHat_{2} \nonumber\\
\strutThree &\phantom{{}={}} \quad + \frac{504 + 630\XOne - 564\XOne^2 + 3803\XOne^3 + 5298\XOne^4 + 1320\XOne^5}{135\XOne^2(1 + \XOne)^2} \bigg\} \stop
\end{align}
\relax%
with the iterated integrals $\chenHat_{i_1 \dots i_k}(\XOne)$ over the kernels of Eqs.~\eqref{eq:momentKernels}-\eqref{eq:momentKernelsTwo}.
Evaluated at the three values of $\XOne$ in Tab.~\ref{tab:moments}, they reproduce its entries for the gluon and pure-singlet functions.
\relax\space

\renewcommand{\theequation}{\ref{app:ellipticMoments}.\arabic{equation}}
\setcounter{equation}{0}
\renewcommand{\thefigure}{\ref{app:ellipticMoments}.\arabic{figure}}
\setcounter{figure}{0}
\renewcommand{\thetable}{\ref{app:ellipticMoments}.\arabic{table}}
\setcounter{table}{0}
\section{Elliptic Functions in the Mellin Moments}
\label{app:ellipticMoments}
Both the coefficient functions and their Mellin moments contain one elliptic sector, and the two are related by the harmonic projection.
This appendix makes the relation explicit.
In the computation of Sec.~\ref{subsec:computation}, the elliptic sector is the two-loop equal-mass sunrise with three massive lines, also known as the banana integral~\cite{Sabry:1962rge,Laporta:2004rb}, whose differential equation on the maximal cut defines the Picard--Fuchs operator
\begin{equation}
\label{eq:bananaPicardFuchs}
\picardFuchs_2 = \dv[2]{\XOne} - \frac{1 - 9\XOne^2}{\XOne(1 + \XOne)(1 + 9\XOne)} \dv{\XOne} + \frac{1 + 3\XOne}{\XOne^2(1 + \XOne)(1 + 9\XOne)} \stop
\end{equation}
Its solutions are the periods of a well-studied elliptic curve~\cite{Bloch:2013tra}. Around infinite $\XOne$, we normalise them such that $\periodSymSquare_0 \to 1$ and
$\periodSymSquare_1 + \periodSymSquare_0 \log\XOne \to 0$, which gives
\begin{align}
\label{eq:bananaPeriods}
\strutThree \periodSymSquare_0 &= 1 - \frac{1}{3\XOne} + \order{\XOne^{-2}} \comma\\
\strutThree \periodSymSquare_1 &= {-}\periodSymSquare_0 \log\XOne - \frac{4}{9\XOne} + \order{\XOne^{-2}} \comma
\end{align}
with the Wronskian determinant, where a dot denotes the derivative with respect to $\XOne$,
\begin{equation}
\label{eq:bananaWronskian}
\periodSymSquare_0\, \dPeriodSymSquare_1 - \periodSymSquare_1\, \dPeriodSymSquare_0 = {-}\frac{9\XOne}{(1 + \XOne)(1 + 9\XOne)} \stop
\end{equation}
For the moments, the $\ep$-factorised form follows from the semisimple--unipotent splitting of the Wronskian matrix without additional transcendental functions, and the integration kernels agree with those of~\cite{Duhr:2024bzt}.

The Mellin moments are the Taylor coefficients of the forward-scattering amplitude around vanishing $\hat{p}$, that is, around vanishing $\bjorkenInv$.
This is a Euclidean point below all thresholds, where
\begin{equation}
\label{eq:momentsPoint}
\sunriseVariable = \frac{\XOne}{\bjorkenInv - 1} \to -\XOne \stop
\end{equation}
In this limit, the period of the coefficient functions turns into the sunrise period.
The Picard--Fuchs operator $\picardFuchs$ of Eq.~\eqref{eq:methodPicardFuchs} and the sunrise operator of Eq.~\eqref{eq:bananaPicardFuchs} satisfy at $\sunriseVariable = -\XOne$
\begin{equation}
\label{eq:periodsCoincide}
\picardFuchs \left[ \frac{\periodSymSquare(\XOne)}{\XOne} \right] = \frac{1}{\XOne}\, \picardFuchs_2 \big[ \periodSymSquare(\XOne) \big]
\end{equation}
for any function $\periodSymSquare(\XOne)$, so that division by $\XOne$ maps the solutions of $\picardFuchs_2$ one-to-one onto those of $\picardFuchs$, and
\begin{equation}
\label{eq:periodMoments}
\period_0(-\XOne) = \frac{1}{\XOne} \big[ \alpha_1\, \periodSymSquare_0(\XOne) + \alpha_2\, \periodSymSquare_1(\XOne) \big] \comma
\end{equation}
with complex numbers $\alpha_1$ and $\alpha_2$.

By contrast, the function $\transcendental$ reduces to a constant.
To see this, we note that at vanishing $\bjorkenInv$ the root $\squareRoot_3$ of Eq.~\eqref{eq:rootsLast} vanishes as
\begin{align}
\label{eq:rootAtZero}
\strutTwo \squareRoot_3 &= \sqrt{\bjorkenInv}\, \hat{\squareRoot}_3 \comma\\
\strutTwo \hat{\squareRoot}_3^2 &= -4\XOne(1 + \XOne) + \order{\bjorkenInv} \comma
\end{align}
whilst $\period$ is regular there, since this is a regular point of $\picardFuchs$.
Integrating Eq.~\eqref{eq:methodTranscendental} at fixed $\XOne$ therefore yields
\begin{align}
\label{eq:transcendentalMoments}
\strutThree \transcendental &= \transcendental^\ast + \sqrt{\bjorkenInv}\, \sum_{k \geq 0} h_k(\XOne)\, \bjorkenInv^k \comma\\
\strutThree h_0 &= \frac{\sqrt{1 + \XOne}}{3\sqrt{-\XOne}} \Big[ (1 + 9\XOne)\, \partial_\bjorkenInv \period - \period \Big]_{\bjorkenInv = 0} \comma
\end{align}
where the coefficients $h_k$ are linear combinations of $\period$ and $\partial_\bjorkenInv \period$ at vanishing $\bjorkenInv$ with algebraic prefactors.
Along the line of vanishing $\bjorkenInv$, the $\dd{\XOne}$ component of $\dd{\transcendental}$ is proportional to $\sqrt{\bjorkenInv}$ and vanishes.
The integration constant $\transcendental^\ast$ is thus independent of $\XOne$ and can be absorbed into the boundary constants.
As the forward-scattering amplitude is analytic at vanishing $\hat{p}$, all half-integer powers of $\bjorkenInv$ cancel.
Consequently, the elliptic functions enter the Mellin moments only through the sunrise period, its derivative and iterated integrals over kernels built from them, whereas the function $\transcendental$ itself drops out.

\providecommand{\href}[2]{#2}\begingroup\raggedright\endgroup

\end{document}